\documentclass[]{pasj02} 
\usepackage{natbib} 
\usepackage{url}

\jyear{2026}
\Received{}
\Accepted{}

\begin{document} 

\title{ Deep H$\alpha$ imaging of Stephan's Quintet: Extended Diffuse Ionized Gas in the Compact Galaxy Group}

\author{
 Michitoshi \textsc{YOSHIDA},\altaffilmark{1}\altemailmark\orcid{0000-0002-9948-1646} \email{michitoshi.yoshida@nao.ac.jp} 
 Masafumi \textsc{YAGI},\altaffilmark{2}\orcid{0000-0001-7550-2281}
 and 
 Yutaka \textsc{KOMIYAMA}\altaffilmark{3}\orcid{0000-0002-3852-6329}
}
\altaffiltext{1}{Subaru Telescope, National Astronomical Observatory of Japan, 2-21-1 Osawa, Mitaka, Tokyo 181-8588, Japan}
\altaffiltext{2}{Astronomy Data Center, National Astronomical Observatory of Japan, 2-21-1 Osawa, Mitaka, Tokyo 181-8588, Japan}
\altaffiltext{3}{Department of Advanced Sciences, Faculty of Science and Engineering, Hosei University, 3-7-2 Kajino-cho, Koganai, Tokyo 184-8584, Japan}



\maketitle

\begin{abstract}

We present deep Subaru/Suprime-Cam H$\alpha$+[N\,{\sc ii}], $B$-band, and $R_{\rm C}$-band imaging of Stephan's Quintet (HCG~92), providing a wide-field view of the warm ionized gas associated with the compact galaxy group.
The observations reveal that the well-known shock ridge, the bridge connecting NGC~7319 and the ridge, the prominent star-forming regions, SQ-A and SQ-B, and numerous compact star-forming knots are embedded within a much larger network of diffuse and filamentary ionized gas.
Several ionized gas clouds and knots coincide with blue stellar populations seen in the $B-R_{\rm C}$ color maps, indicating ongoing star formation within stripped gas complexes.
We confirm a close spatial correspondence between the ionized gas and molecular gas traced by ALMA.
The faint H$\alpha$ emission closely follows the distribution of warm H$_2$ and diffuse X-ray emission, including regions well beyond the brightest shock features.
These correlations indicate that ionized, molecular, and hot gas components coexist throughout much of the intragroup medium.
The total H$\alpha$ luminosity of the ionized structure, excluding the central region of NGC~7319, is estimated to be 
$9.2 \times 10^{41}$ erg~s$^{-1}$.
Broadband imaging further reveals detailed stellar structures, including tidal tails, spurs, shells, and color variations associated with different stellar populations.

\end{abstract}


\section{Introduction}\label{intro}

Galaxy interactions are among the key processes driving galaxy evolution.  
In the hierarchical structure formation scenario, stellar systems formed at early epochs grow into galaxies through repeated mergers with other systems.  
Subsequently, galaxies interact with one another, exchanging and accumulating gas and stars.  
These interactions, accompanied by both enhanced and, in some cases, suppressed star formation, reshape galactic morphologies and promote their evolution into more massive systems.  
Galaxy interactions occur frequently in environments with high galaxy densities, such as galaxy clusters and groups, and play a crucial role in accelerating galaxy evolution.  
In particular, compact groups exhibit number densities comparable to, or even exceeding, those in the central regions of massive clusters \citep{Hickson1982}, making them especially efficient sites of galaxy-galaxy interactions.

Stephan's Quintet (\citealt{Stephan1877}; also known as HCG 92: \citealt{Hickson1982}; hereafter SQ) is a compact group of galaxies at a distance of $\sim$90~Mpc, currently undergoing intense interactions.
Evidence for such interactions has been observed at a wide range of wavelengths.  
\citet{Arp1972} first identified two parallel tidal tails (the inner and outer tails) extending eastward from the central region of the group in deep optical images.  
The distribution of neutral hydrogen (H\,{\sc i}) on the eastern side of SQ roughly traces these tidal tails, although with some displacement from the stellar component \citep{Shostak1984, Williams2002}.  
The H\,{\sc i} tail extends from the base of the outer tail toward the tip of the inner tail and then continues northward \citep{Williams2002}. 
Recently, \citet{Rajpurohit2026} carried out deep H\,{\sc i} observations with MeerKAT, revealing the detailed structure and additional new components of the H\,{\sc i} gas inside SQ.
In addition to these prominent tidal features, diffuse stellar components surround the main body of SQ \citep{Duc2018}.  
A linear stellar branch extends northward from the inner tail, spatially associated with the northern tip of the H\,{\sc i} tail and several ionized-gas knots \citep{Duc2018, Duarte2019}.

The galaxies in SQ can be divided into two kinematic subgroups with velocities of approximately 5600-6000 km~s$^{-1}$ (low-velocity component) and 6700-7000 km~s$^{-1}$ (high-velocity component).  
Optical emission-line and H\,{\sc i} observations further divide these into five velocity components:  
the 5700 component (5600-5900 km~s$^{-1}$), 6000 component (5900-6100 km~s$^{-1}$), 6300 component (6100-6500 km~s$^{-1}$), 6600 component (6500-6800 km~s$^{-1}$), and 6900 component (6800-7000 km~s$^{-1}$) \citep{Duarte2019, Rajpurohit2026}.  
NGC~7318B, belonging to the low-velocity component, is thought to be plunging at high speed into the high-velocity system centered on NGC~7319 \citep{Renaud2010, Hwang2012}. 

A north-south elongated structure (the ``shock ridge''), likely produced by the large-scale shock induced by a collision between NGC~7318B and NGC~7319, has been observed in radio continuum \citep{Allen1972, Thompson1980}, dust emission \citep{Guillard2010, Natale2010, Appleton2023}, radio emission lines \citep{Guillard2012, Emonts2025, Maeda2025}, mid-infrared forbidden lines \citep{Appleton2013}, H$_2$ emission \citep{Appleton2006, Cluver2010, Appleton2017, Appleton2023}, optical emission lines \citep{Ohyama1998, Sulentic2001, Xu2003, Iglesias2012, Duarte2019, Duarte2021, Yttergren2021, Arnaudova2024}, ultraviolet \citep{Xu2005, Guillard2022}, and X-rays \citep{Trinchieri2003, Trinchieri2005, Osullivan2009}.  
Another prominent structure is the ``bridge'', observed in CO, H$_2$, dust, and H$\alpha$ emission, which runs east-west and appears to connect the central region of NGC~7319 with the shock ridge (e.g., \citealt{Xu2025}). 
Several active star-forming regions are present (e.g., \citealt{Fedotov2011,Trancho2012,Konstantopoulos2014,Duarte2021}), including SQ-A \citep{Xu1999} at the northern edge of the ridge and SQ-B \citep{Lisenfeld2002} near the eastern end of the inner tail .  
Recent observations by \citet{Xu2025} suggest that SQ-A was formed through a high-velocity collision between pre-existing intragroup gas associated with the high-velocity component and gas belonging to the intruder NGC~7318B.  
SQ-B and several star-forming knots in the inner tail and its northern branches share similar radial velocities, indicating that they were formed within the inner tail \citep{Duarte2019, Duarte2021}.

As mentioned above, multi-phase gas and dust structures resembling tidal features have been identified, and numerous observations have revealed their complex morphology in SQ. 
These structures are thought to arise from multiple interactions among the intruder galaxy (NGC~7318B), the intergalactic medium, and the member galaxies (e.g., \citealt{Moles1997, Renaud2010, Hwang2012}).
SQ thus provides an ideal laboratory for studying how galaxy interactions influence the evolution of compact galaxy groups and their member galaxies.
Optical emission lines serve as an important probe of gas at temperatures of order $10^4$~K; however, optical emission-line imaging or spectroscopy to date have been relatively shallow or have had limited field-of-view compared with observations at other wavelengths, and in particular, extended low-surface-brightness components have not been subjected to sufficiently detailed comparative studies.
To investigate the detailed structure of the warm ionized gas in SQ, we carried out deep optical imaging observations with the Suprime-Cam attached to the Subaru Telescope.
In this paper, we present the results and compare them with observations at other wavelengths, and we also discuss the distributions of stars and dust.

Throughout the paper, we adopt a redshift of 0.0215 in the barycentric frame.
It corresponds to a luminosity distance to SQ of 91.7~Mpc with respect to the CMB, and 1\arcsec\ corresponds to 427~pc (NASA/IPAC Extragalactic Database (NED)\footnote{\url{http://ned.ipac.caltech.edu}}).

\begin{figure}
 \begin{center}
  \includegraphics[width=8cm]{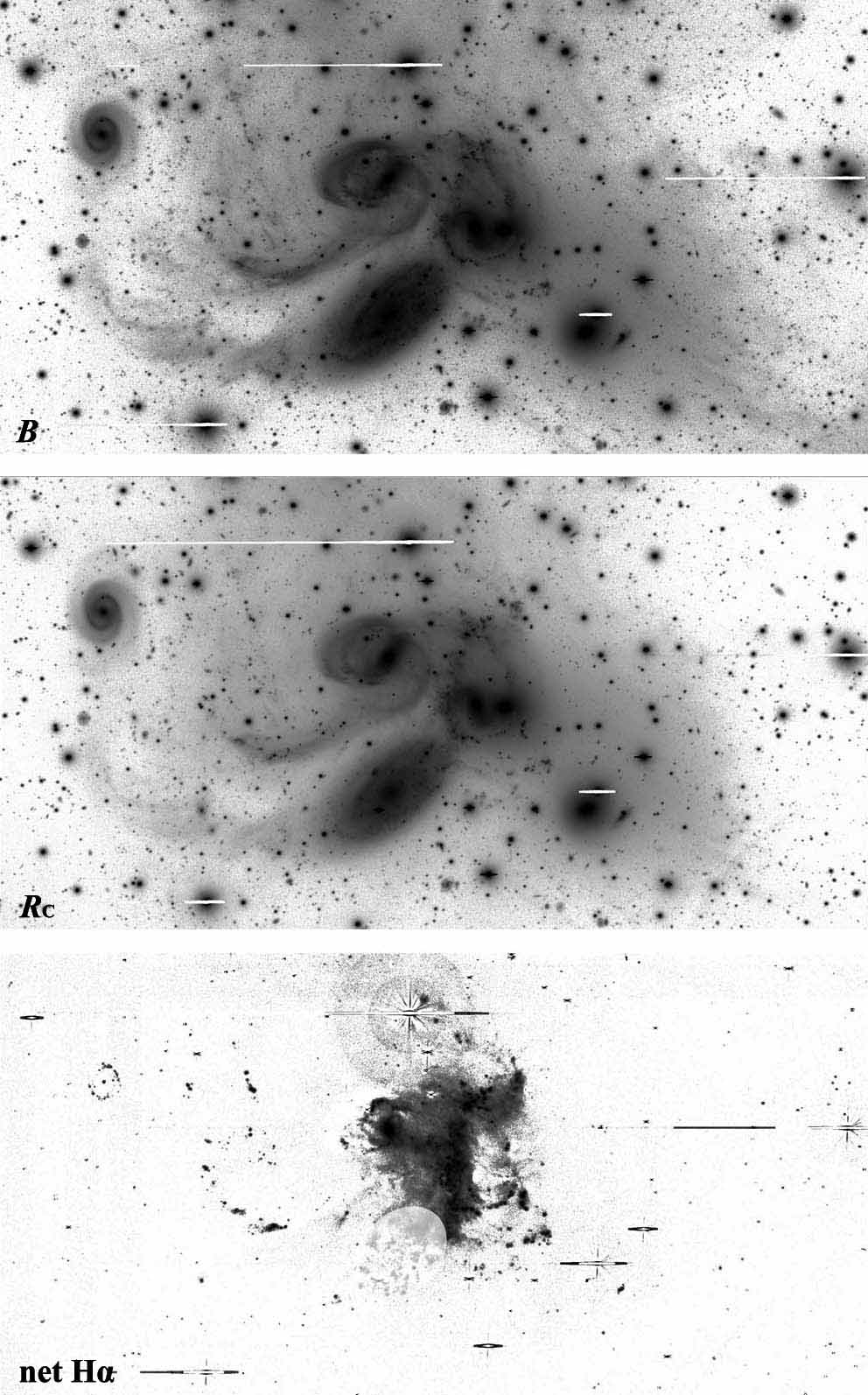} 
 \end{center}
\caption{ $B$-band, $R_{\rm C}$-band, and net H$\alpha$+[N\,{\sc ii}] images of SQ. The image size is $9^\prime.8 \times 5^\prime.5$ centered at ($\alpha$, $\delta$) $=$ ($\timeform{22h35m59s}$, $\timeform{33D57'59''}$). 
An overlapped region of the [S\,{\sc ii}] emission of NGC~7320 (south-east of the shock ridge) is overlaid by a half-transparent thin gray color ellipse in the net H$\alpha$ image. Please see figure~\ref{fig:Ha-large} for the detailed position of the overlapped region.
{Alt text: Three gray scale images.}
}\label{fig:BRHa}
\end{figure}

\section{Observations}\label{sec:obs}

We conducted $B$-band, $R_{\rm C}$-band, and H$\alpha$+[N\,{\sc ii}] narrow-band imaging of SQ using the Suprime-Cam \citep{Miyazaki2002} on the Subaru Telescope on 2009 May 25 and 26 (UT).
For the H$\alpha$+[N\,{\sc ii}] observations, we used the N-A-L671 narrow-band filter \citep{Yagi2007,Yoshida2016}, which has a central wavelength of 6712~\AA\, and a full width at half maximum (FWHM) of 120~\AA.
The sky conditions were clear and photometric throughout the observing run, with seeing ranging from 0\farcs7 to 0\farcs8 (table~\ref{tab:obslog}).
Multiple dithered exposures, offset by approximately 84\arcsec, were obtained in each filter to fill the CCD gaps of Suprime-Cam.
We used several field stars in the field of view for flux calibration.
The photometric zero points were calibrated using SDSS DR12 \citep{Alam2015} stars.
The transformation from the SDSS photometric system to the Suprime-Cam system is given in \citet{Yoshida2016}.

\begin{table}
  \tbl{Journal of the observations}{%
  \begin{tabular}{cccc}
      \hline
      Filter   & PSF size & SB$_{\rm lim}$            & Exposure \\
                     & [arcsec] & [ABmag arcsec$^{-2}$] & [sec]     \\
      \hline
      N-A-L671 & 0.71      &     26.0                    &  5$\times$900 \\
      $B$          & 0.69      &     27.1                   &  4$\times$300 \\
      $R_{\rm C}$ & 0.84  &     26.3                   &  4$\times$180 \\
      N-A-L656 & 0.75      &   -                       &  4$\times$240 \\
      \hline
    \end{tabular}}\label{tab:obslog}
\end{table}

\begin{figure*}
 \begin{center}
  \includegraphics[width=16cm]{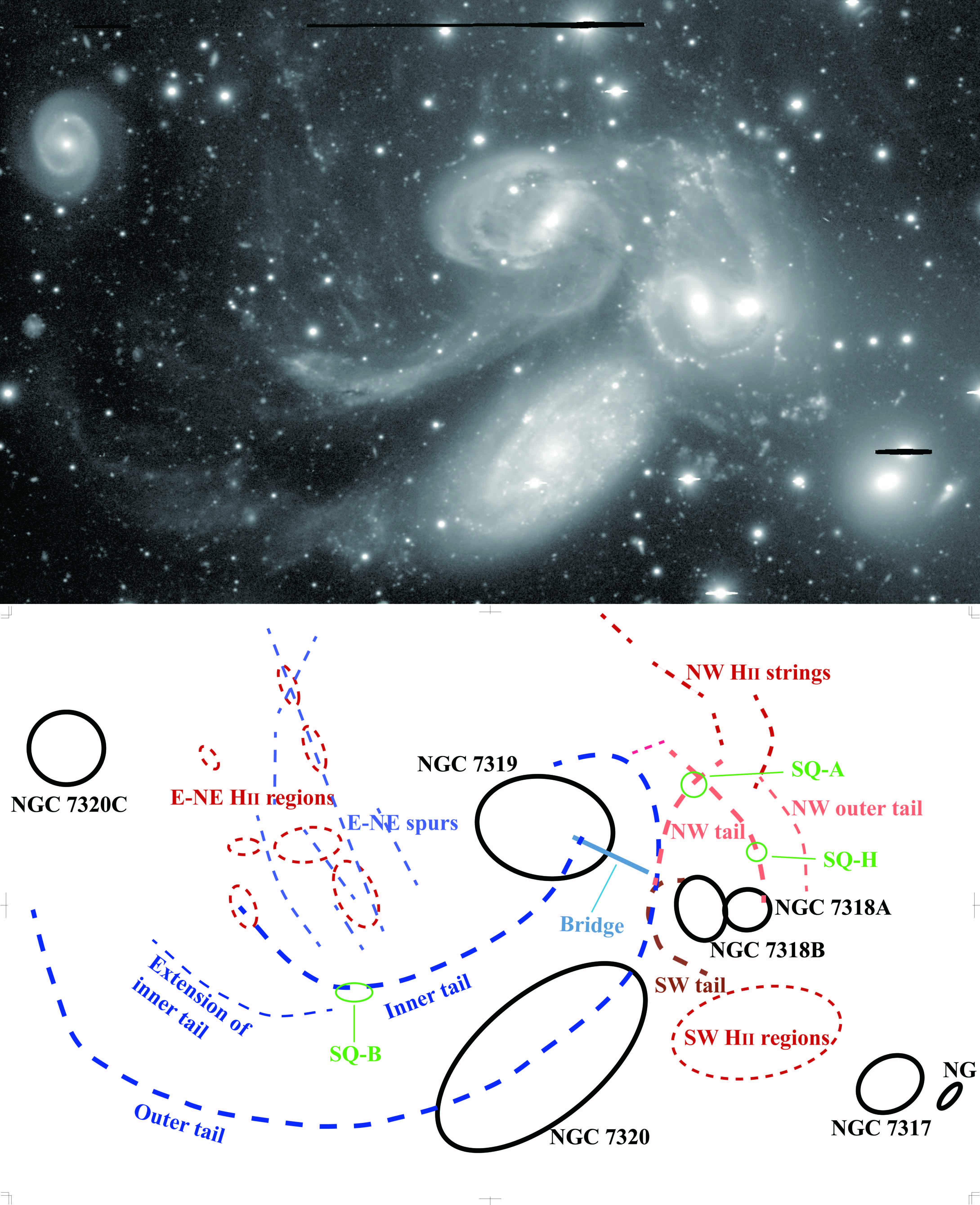} 
 \end{center}
\caption{ The $B$-band image of SQ taken in this study (top panel) and a schematic view of the various features in the system (bottom panel). In addition to the features indicated in figure~1 of \citet{Renaud2010}, features identified by several works and this work are labeled in the bottom panel. A galaxy labeled as ``NG'' in the bottom right corner is a M82-like dwarf galaxy identified by \citet{Duarte2019}. 
{Alt text: A gray scale image on the top and a schematic drawing on the bottom.}
}\label{fig:Schematic}
\end{figure*}

In addition to the three bands observations, we conducted rest-frame H$\alpha$+[N\,{\sc ii}] narrow-band imaging on 2009 August 22 (UT).
For this observation, we used the N-A-L656 narrow-band filter.
The central wavelength and FWHM of the filter were 6562~\AA\, and 120~\AA , respectively.
We obtained four 240~seconds frames for the N-A-L656.
We did not perform detailed flux calibration for the N-A-L656 data, because the main purpose of this data is to estimate the contamination region of [S\,{\sc ii}]$\lambda\lambda$6717,6731 emission of NGC~7320 on the H$\alpha$+[N\,{\sc ii}] emission region of SQ.

\section{Data Reduction}\label{sec:reduction}

Data reduction was carried out following standard procedures.
Overscan subtraction, flat-fielding, distortion correction, sky subtraction, and mosaicking were performed using the custom Suprime-Cam reduction package, nekosoft \citep{Yagi2002}.  
During overscan subtraction, we also applied cross-talk and inter-CCD gain corrections \citep{Yagi2012}.  

For the $B$- and $R_{\rm C}$-band frames, sky flats were constructed from a number of object frames obtained during the same observing run and used for flat-fielding.
For the N-A-L671 frames, dome flats were used.
After aligning the frames spatially and matching their scales, we combined the exposures for each band following the procedure described in \citet{Yoshida2016}.  
The limiting surface brightness was estimated by performing aperture photometry on randomly sampled blank regions using 2\arcsec\, apertures. 
The PSF FWHMs and limiting surface brightnesses of the final $B$, $R_{\rm C}$, and N-A-L671 images are listed in table~\ref{tab:obslog}.

To obtain a net H$\alpha$+[N\,{\sc ii}] image, we subtracted a scaled $R_{\rm C}$-band frame from the N-A-L671 frame.  
We then corrected the emission-line-free $R_{\rm C}$ image by subtracting the net H$\alpha$+[N\,{\sc ii}] image multiplied by a factor of 0.201 from the scaled $R_{\rm C}$ frame.  
These subtraction procedures follow the method described in \citet{Yoshida2016}.
The net H$\alpha$+[N\,{\sc ii}] count per pixel is converted to H$\alpha$+[N\,{\sc ii}] surface brightness in units of erg~s$^{-1}$ cm$^{-2}$ arcsec$^{-2}$ unit by following the method in \citet{Yagi2017} assuming that the emissions are at $z = 0.0215$.
In this study, we use the H$\alpha$+[N\,{\sc ii}] isophote for the flux measurement, and then convert the isophotal flux to the net H$\alpha$ flux by assuming a typical ratio of log([N\,{\sc ii}$]\lambda$6584/H$\alpha$) $ = -0.6$.

Data reduction for the N-A-L656 was carried out in the same manner for the N-A-L671 frames.
We subtract a scaled $R_{\rm C}$-band frame from the reduced N-A-L656 frame to obtain a net H$\alpha$+[N\,{\sc ii}] image of NGC~7320.
We did not perform flux calibration for the net H$\alpha$+[N\,{\sc ii}] image of NGC~7320.

\begin{figure*}
 \begin{center}
  \includegraphics[width=16cm]{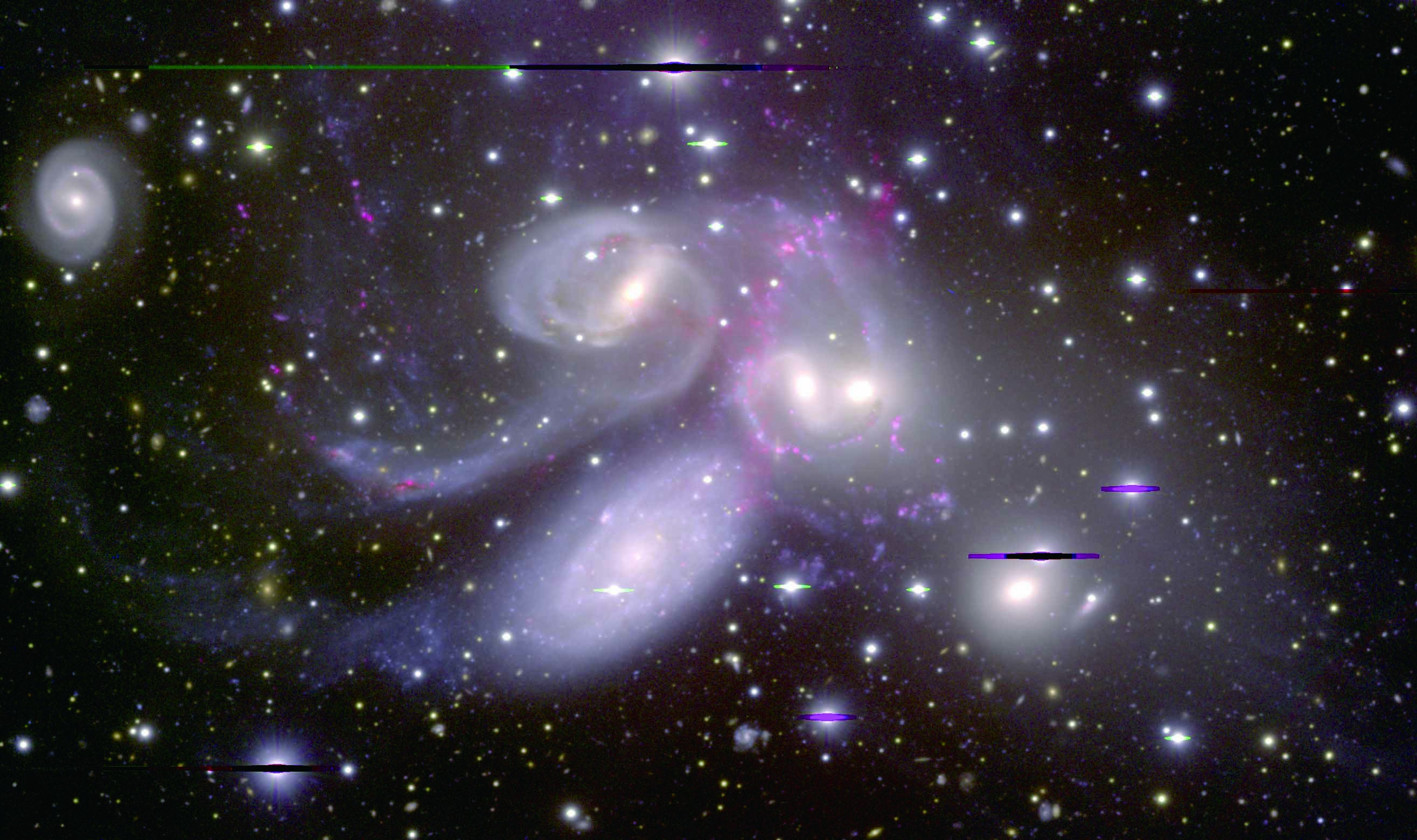} 
 \end{center}
\caption{ Pseudo-color image of SQ. $B$, $R_{\rm C}$, and N-A-L671 images are attributed to blue, green, and red colors.
{Alt text: A pseudo-color image.}
}\label{fig:Color}
\end{figure*}

The reduced $B$-band, $R_{\rm C}$-band, and net H$\alpha$+[N\,{\sc ii}] images are presented in figures~\ref{fig:BRHa}.  
A schematic view of the various features in SQ is shown in figure~\ref{fig:Schematic}.
A pseudo-color composite image using $B$ (blue), $R_{\rm C}$ (green), and N-A-L671 (red) images is shown in figure~\ref{fig:Color}.
An enlarged view of the net H$\alpha$+[N\,{\sc ii}] image is shown in figure~\ref{fig:Ha-large}.
The H$\alpha$+[N\,{\sc ii}] emission of NGC~7320 derived from the N-A-L656 frames is overlaid on the net H$\alpha$+[N\,{\sc ii}] image of SQ as blue colored regions in figure~\ref{fig:Ha-large} to indicate plausible contamination areas of the [S\,{\sc ii}] emission of NGC~7320.

\section{Extended diffuse ionized gas}\label{sec:diffuse}

\begin{figure*}
 \begin{center}
  \includegraphics[width=16cm]{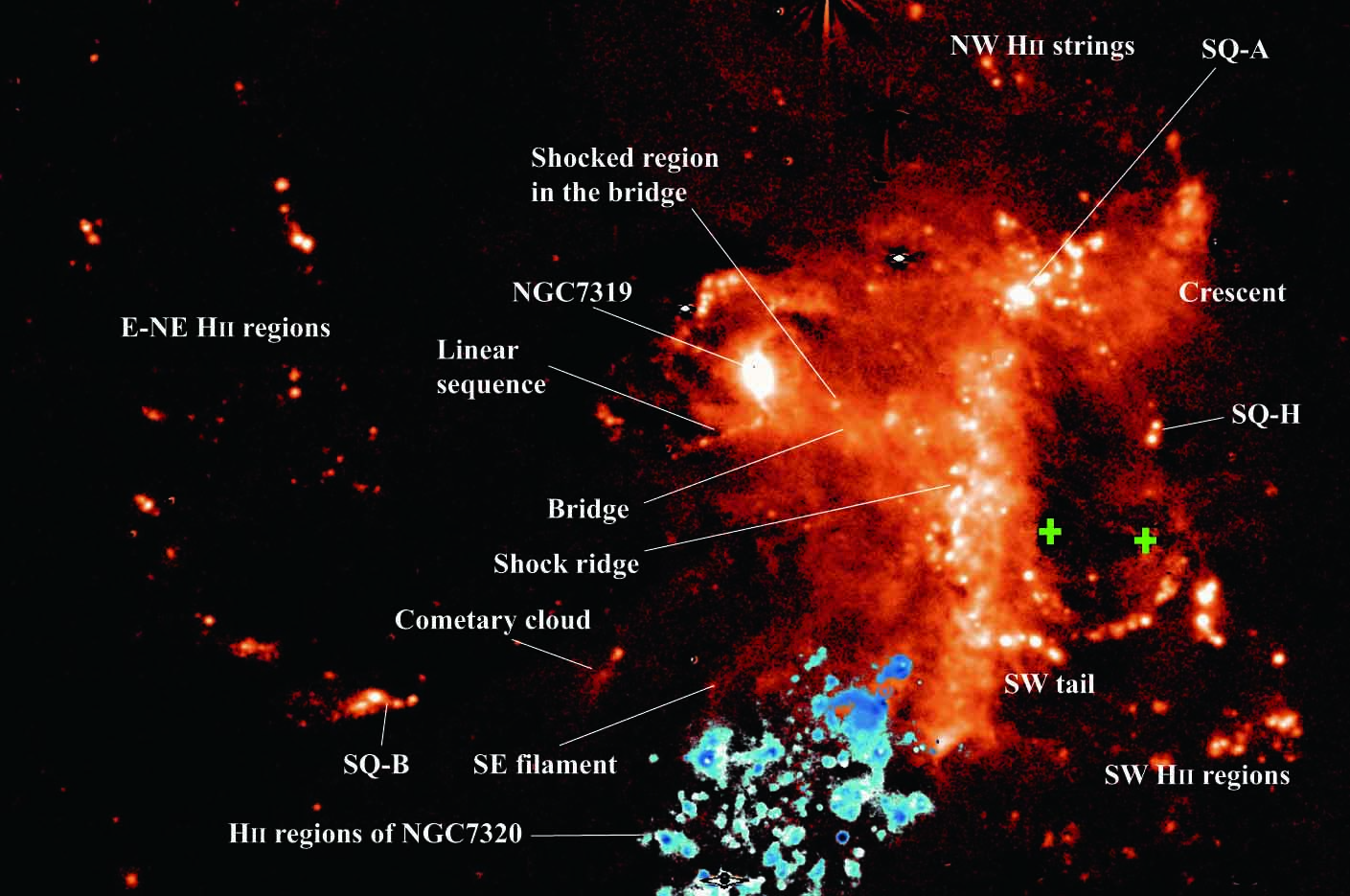} 
 \end{center}
\caption{ Enlarged net H$\alpha$+[N\,{\sc ii}] image of SQ. The image size is $4^\prime.9 \times 3^\prime.1$ centered at ($\timeform{22h36m05.1s}$, $\timeform{33D58'37''}$).
A net H$\alpha$+[N\,{\sc ii}] image of NGC~7320 (the continuum subtracted N-A-L656 image; see text) is overlaid (blue color) for indicating plausible contamination area of the [S\,{\sc ii}] emission of NGC~7320.
Two green crosses in the right-hand side of the image are the nucleus positions of NGC~7318A (right) and NGC~7318B (left), respectively.
{Alt text: A white - orange - black colored image. Whiter is brighter in {H$\alpha$}+[NII] emission.}
}\label{fig:Ha-large}
\end{figure*}

The Subaru H$\alpha$+[N\,{\sc ii}] image obtained in this study reveals the full extent of the warm ionized gas in SQ as shown in figure~\ref{fig:Ha-large}.
We inferred the overlapped region of the [S\,{\sc ii}]$\lambda\lambda$6717,6731 emission of the foreground galaxy NGC~7320 by the continuum subtracted N-A-656 image, which represents the H$\alpha$+[N\,{\sc ii}] emitting region of NGC~7320.
The overlapped region is shown in blue-colored filaments in figure~\ref{fig:Ha-large}.
Well-known structures, including the shock ridge, the ``bridge'', the starburst regions SQ-A and SQ-B, and numerous star-forming knots, are embedded within diffuse H$\alpha$+[N\,{\sc ii}] emission.
Although faint diffuse ionized gas between SQ-A and NGC~7319 and on the southeastern side of the shock ridge had been marginally detected in earlier studies \citep{Ohyama1998, Sulentic2001, Trinchieri2003, Trinchieri2005}, our deep imaging clearly reveals these structures.
Recent integral-field spectroscopy with WEAVE has also detected signatures of this diffuse gas \citep{Arnaudova2024}, but its limited field of view prevented a full characterization of the global structure.
The extent of the central body of the ionized gas reaches $\sim$130-140\arcsec\, ($\sim$60~kpc) at maximum in the east-west and north-south directions.

To the west of SQ-A, faint H$\alpha$+[N\,{\sc ii}] emission forms a crescent-shaped structure.
Although previously reported \citep{Xu2003, Trinchieri2005, Duarte2019, Duarte2021}, the Subaru data resolve filamentary substructures and several compact knots within it.
The northwestern edge bends northward and connects to a chain of ionized clouds (``NW H\,{\sc ii} strings'' in figure~\ref{fig:Ha-large}) extending toward the northeast.
These clouds continue further north and northeast of the shock ridge, forming a sequence likely associated with star-forming regions.
The northwestern tip of the crescent structure corresponds to Region~38 of \citet{Sulentic2001}, which has a velocity of 7078~km~s$^{-1}$---among the highest in SQ.
On the other hand, SITELLE observations detected some low velocity ($\sim$6100 km~s$^{-1}$) components around this region \citep{Duarte2019}.
CO and H\,{\sc i} observations also revealed the multi-kinematic nature of gas in this region \citep{Maeda2025, Rajpurohit2026}.

Diffuse ionized gas also extends southwestward from SQ-A toward SQ-H \citep{Arnaudova2024}.
South of SQ-H, faint H$\alpha$ emission appears to extend toward the bulge of NGC~7318A; however, this feature should be interpreted with caution, as residual continuum contamination may remain in the narrow-band image due to the bright stellar continuum of the galaxy.
Indeed, \citet{Yttergren2021} reported no significant H$\alpha$ emission from the nucleus of NGC~7318A.
Nevertheless, a thin filament extending eastward from the nucleus spatially coincides with a feature in the $B-R_{\rm C}$ color map (section~\ref{sec:star}), suggesting that it is real and may represent a chain of dust-rich star-forming regions.
The structure extending southward from the nucleus connects to star-forming regions along the southern spiral arm and to an H$\alpha$-emitting filament extending further south.
As shown in previous studies, both SQ-A and the shock ridge consist of numerous knots and clumps.

Diffuse ionized gas is also detected between NGC~7319 and SQ-A.
Several blobs embedded within this faint emission exhibit filamentary morphology.
As discussed in section~\ref{sec:star}, these blobs exhibit blue colors, indicating ongoing star formation.
Recent MeerKAT observations revealed an H\,{\sc i} bridge in this region (the ``northern bridge'' in \citealt{Rajpurohit2026}; hereafter ``N~Bridge'').
The ionized gas blobs near the bright star west-northwest of NGC~7319 show strong spatial correspondence with this H\,{\sc i} bridge, suggesting that they are star-forming regions embedded within tidally stripped H\,{\sc i} gas.

The ``bridge'' connecting NGC~7319 and the shock ridge is clearly visible in our narrow-band image.
This linear feature, extending from NGC~7319 through the shock ridge toward NGC~7318B, has been detected in optical emission lines, infrared observations with Spitzer \citep{Cluver2010} and JWST \citep{Appleton2023}, and X-ray observations with Chandra \citep{Osullivan2009} and XMM-Newton \citep{Trinchieri2003}.
MeerKAT observations also revealed a corresponding H\,{\sc i} structure (the ``southern bridge'' in \citealt{Rajpurohit2026}; hereafter ``S~Bridge'').
Several bright ionized clouds are embedded within the bridge.
One cloud, located approximately 20\arcsec west of NGC~7319, has been suggested by JWST observations to correspond to a shock front \citep{Appleton2023}.
In addition, faint ionized gas extends southeast from the bridge and reaches $\sim$70\arcsec\, east from the shock ridge.

\begin{figure*}
 \begin{center}
  \includegraphics[width=16cm]{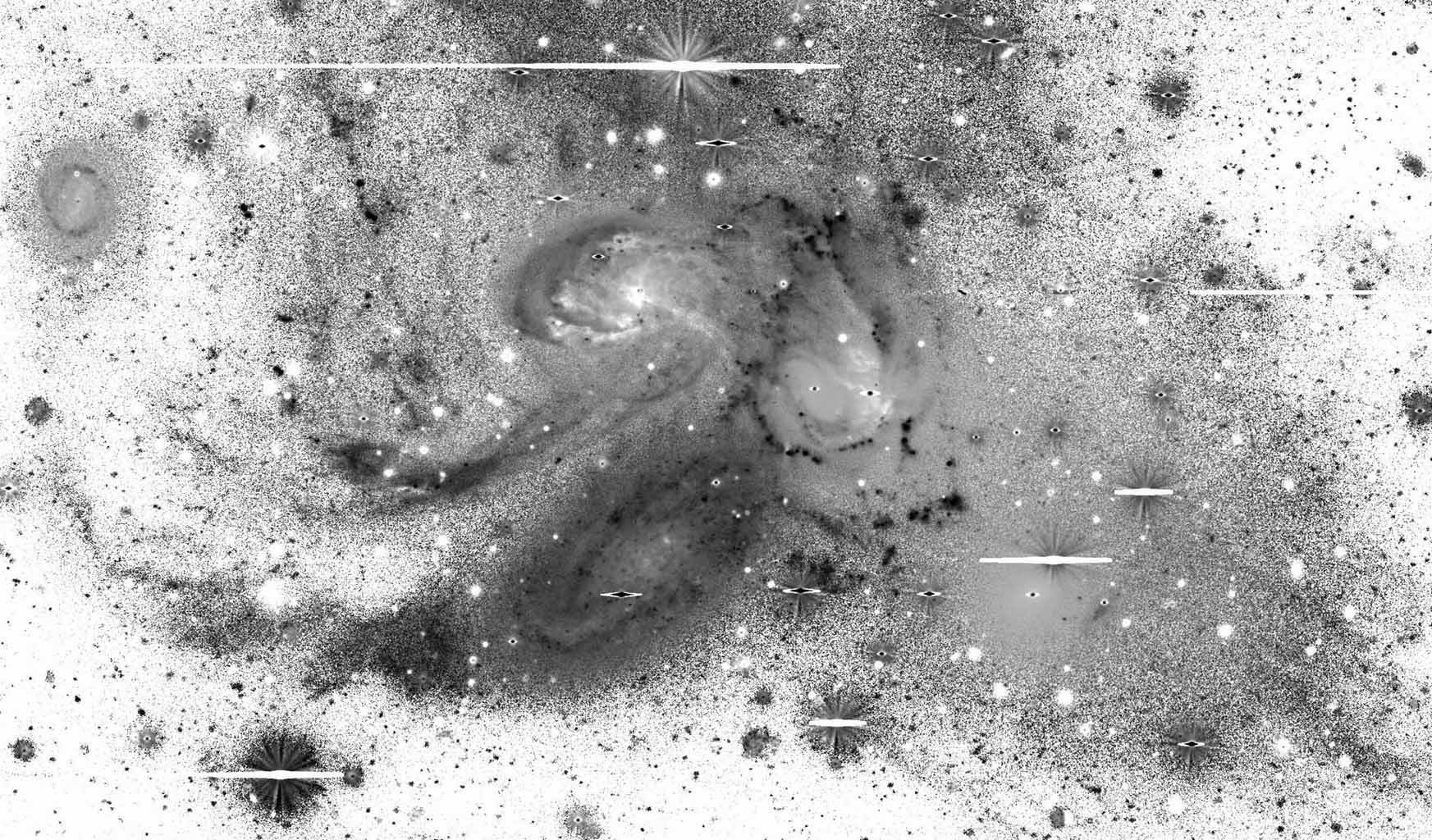} 
 \end{center}
\caption{ $B-R_{\rm C}$ color image of SQ. 
$B-R_{\rm C}$ colors from 0.0 (black) to 1.7 (white) are shown.
The Milky Way reddening is not corrected.
{Alt text: A gray scale image. }
}\label{fig:B-R}
\end{figure*}

These components were previously detected in the narrow-band imaging of \citet{Trinchieri2005}, but the Subaru data reveal them with greater clarity, revealing embedded knots and filamentary structures.
The southernmost part overlaps with [S\,{\sc ii}] emission from the foreground galaxy NGC~7320 (the overlap region is indicated as blue-colored blobs in figure~\ref{fig:Ha-large}).
Several knots are also present within this diffuse region.
Although their ionization source is uncertain, their spatial correlation with blue knots in the $B-R_{\rm C}$ map shown in the following section (figure~\ref{fig:B-R}) suggests that they are likely star-forming regions.

SQ-B lies at the southeastern bend of the inner tail.
North of SQ-B, a group of H$\alpha$ clouds (``E-NE H\,{\sc ii} regions'' in figure~\ref{fig:Ha-large}; see also figure~\ref{fig:Schematic}) is distributed along the H\,{\sc i} tail identified by \citet{Williams2002}.
Some of these clouds were first identified and observed by \citet{Mendes2004}.
They share kinematics with the H\,{\sc i} gas with small velocity dispersions \citep{Mendes2004, Duarte2019}, suggesting that they formed within gas stripped during the formation of the inner tail.
Our image reveals additional clouds around $\sim$30\arcsec north of SQ-B, whereas some of them may be background emission-line galaxies detected in [O\,{\sc iii}]$\lambda$5007, H$\beta$, or [O\,{\sc ii}]$\lambda$3727.

Around $\sim$10\arcsec\, south of the nucleus of NGC~7319, we detect a nearly linear east-west sequence of ionized clouds (``linear sequence'' in figure~\ref{fig:Ha-large}).
This feature was not clearly identified in earlier optical observations.
Another ionized cloud is found approximately 34\arcsec\, ($\sim$14.5~kpc) east of this structure, consistent with detections in \citet{Sulentic2001}, \citet{Trinchieri2005}, or \citet{Duarte2019}.

The total H$\alpha$ flux of SQ except for the central region of NGC~7319, SQ-B, and E-NE H\,{\sc ii} regions is $9.2 \times 10^{-13}$ erg~s$^{-1}$~cm$^{-2}$.
In this photometry, we first mask point sources, which would be foreground objects.
We also mask the region where contamination of the [S\,{\sc ii}] emission of NGC~7320 is expected.
The flux above a H$\alpha$+[N\,{\sc ii}] surface brightness of $2.5 \times 10^{-17}$ erg~s$^{-1}$~cm$^{-2}$~arcsec$^{-2}$ is integrated
after a smoothing by a $\sigma=0.6$ arcsec Gaussian kernel to suppress the fluctuation around the isophote.
We then corrected the H$\alpha$ flux for Galactic extinction with $A$(H$\alpha$ at $z=0.0215$) $=0.16$~mag.
It is known that the [N\,{\sc ii}]$\lambda$6584/H$\alpha$ ratio varies significantly across the system, 
from log~([N\,{\sc ii}]$\lambda$6584/H$\alpha$) $\approx -0.7$ to $ -0.5$ in star-forming regions to $\approx0.0$ in the nucleus of NGC~7319 \citep{Duarte2021}.
We adopted a representative value of log~([N\,{\sc ii}]$\lambda$6584/H$\alpha$) $= -0.6$ because spatially resolved measurements for the whole area of SQ are not available.

The resulting total H$\alpha$ luminosity is { estimated to be} $9.2 \times 10^{41}$ erg~s$^{-1}$, which is comparable to the H$_2$ and X-ray (0.5-2.0~keV) luminosities ($L_{\rm H_2} \sim 1.0 \times 10^{42}$ erg~s$^{-1}$, \citealt{Cluver2010}; $L_{\rm X} \sim 8.0 \times 10^{41}$ erg~s$^{-1}$, \citealt{Trinchieri2005}).
To extract the flux of the extended component, we subtract the flux above a surface brightness of 
1.0 $\times 10^{-16}$ erg~s$^{-1}$~cm$^{-2}$~arcsec$^{-2}$ in H$\alpha$+[N\,{\sc ii}].
The H$\alpha$ luminosity of the extended component is $3.7 \times 10^{41}$ erg~s$^{-1}$, meaning that the extended gas contributes to about 40\% of the H$\alpha$ flux of SQ.
The H$\alpha$ luminosity of E-NE H\,{\sc ii} regions plus SQ-B is 3.2 $\times 10^{40}$ erg~s$^{-1}$.

The H$\alpha$ luminosity estimated for the extended gas may be the upper limit.
There is a morphological coincidence among the H$\alpha$+[N\,{\sc ii}] emission, mid-infrared H$_2$ emission and X-ray (see section~\ref{sec:comp}), suggesting that shock may significantly contribute the excitation of the warm ionized gas in the extended region.
Shocked gas ordinarily exhibits a [N\,{\sc ii}]/H$\alpha$ emission line intensity ratio larger than our assumption, log~([N\,{\sc ii}]$\lambda$6584/H$\alpha$) $= -0.6$ (e.g., \citealt{Dopita1995}).
In fact, some parts of the shock ridge show log~([N\,{\sc ii}]$\lambda$6584/H$\alpha$) $\sim 0$ \citep{Xu2003, Arnaudova2024}.
If this is the case, our assumption gives over estimation for the H$\alpha$ flux. 
Assuming the extended gas is excited by shock and log~([N\,{\sc ii}]$\lambda$6584/H$\alpha$) $\sim 0$, we obtain that the extended gas contribution to the total H$\alpha$ flux is $\sim$23\%.

Note that the above values are not corrected for internal dust extinction within the group and galaxies.
According to \citet{Duarte2021}, typical extinction $A_{\rm V}$ in the ionized gas region of SQ is $\sim$1-2.
The internal extinction corrected H$\alpha$ luminosities would thus be two to four times larger than the values we derive here.
Regardless of this uncertainty, the luminosity of the warm ionized gas is still consistent within a factor of a few with those of the shocked molecular hydrogen gas and the X-ray emitting hot gas.

\begin{figure}
 \begin{center}
  \includegraphics[width=8cm]{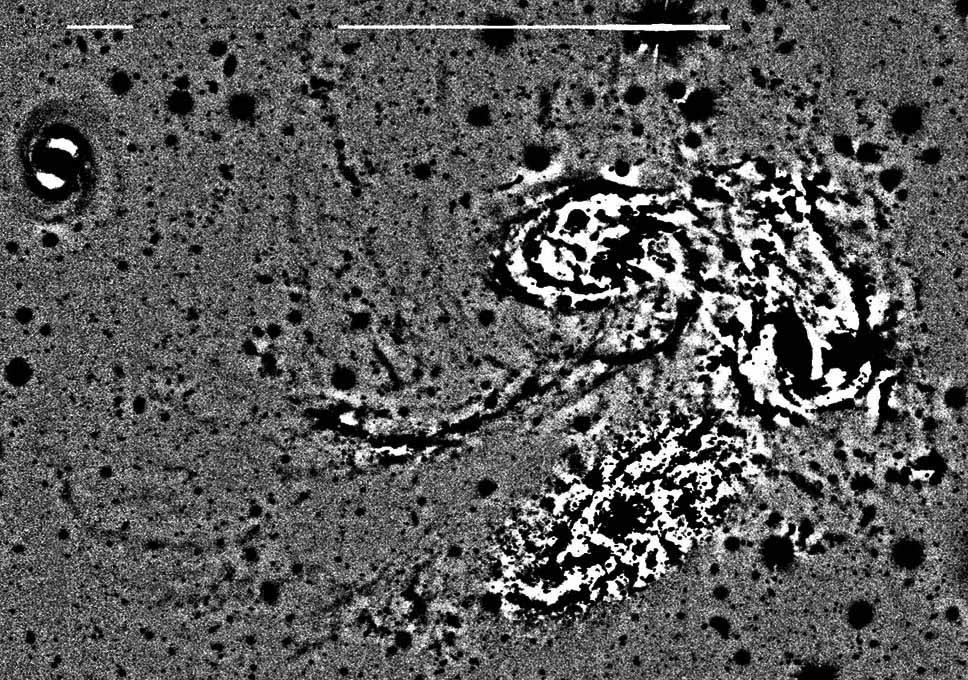} 
 \end{center}
\caption{ Unsharp-masked $B$-band image of SQ. 
{Alt text: A gray scale image.}
}\label{fig:US-B}
\end{figure}

\begin{figure}
 \begin{center}
  \includegraphics[width=8cm]{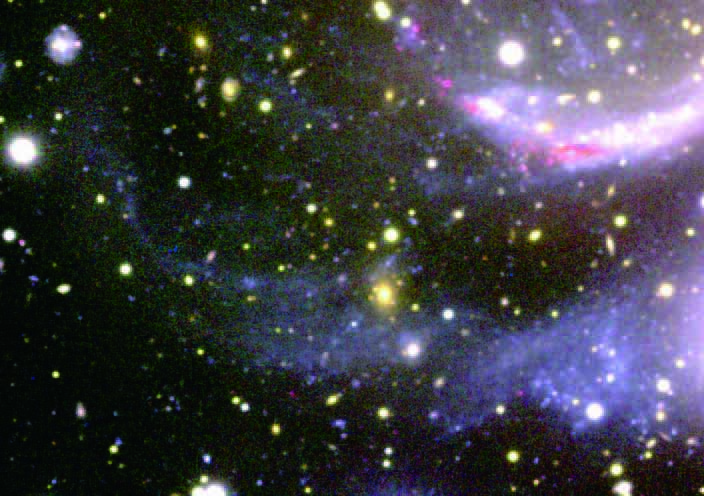} 
 \end{center}
\caption{ Closeup view of the inner tail (on the upper side) and outer tail (on the bottom side). Color attribution is the same as figure~\ref{fig:Color}.
The east side extension of the inner tail (see figure~\ref{fig:Schematic}) and multiple arc-like structures in the outer tail are clearly seen.
{Alt text: A pseudo-color image.}
}\label{fig:Otail}
\end{figure}

\begin{figure}
 \begin{center}
  \includegraphics[width=8cm]{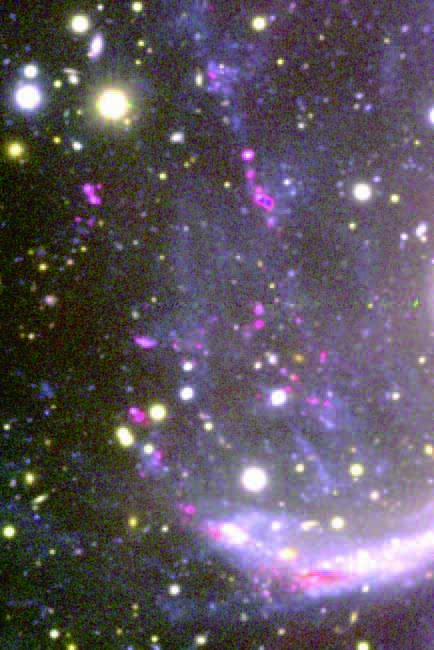} 
 \end{center}
\caption{ Closeup view of the inner tail, E-NE H\,{\sc ii} regions, and E-NE spurs (see also figure~\ref{fig:Schematic}). Color attribution is the same as figure~\ref{fig:Color}.
Many clouds or blobs of E-NE H\,{\sc ii} regions and several filaments comprising E-NE spurs are seen.
{Alt text: A pseudo-color image.}
}\label{fig:Itail}
\end{figure}

\section{Star and dust distributions}\label{sec:star}

An unsharp-masked $B$-band image is shown in figure~\ref{fig:US-B}.
The spiral arms of NGC~7319, the inner tail, and the NW~tails originating from NGC~7318A/B \citep{Renaud2010} are clearly visible.
Although the outer tail is faint, its multiple arc-like structures can be recognized (figure~\ref{fig:Otail}).
Several faint, wiggling spur-like features extend north-northwestward from the inner tidal tail (``E-NE spurs'' in figure~\ref{fig:Schematic}; for detail, see figure~\ref{fig:Itail}).
The longest and relatively bright linear spur, extending $\sim$150\arcsec\, ($\sim$64~kpc) northward from the inner tail, was previously identified by \citet{Duc2018}.

\begin{figure}
 \begin{center}
  \includegraphics[width=8cm]{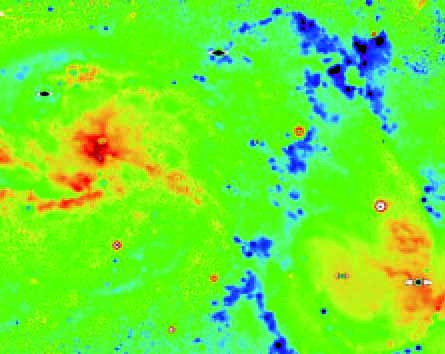} 
 \end{center}
\caption{ $B-R_{\rm C}$ image of the central region of SQ. $B-R_{\rm C}$ colors from 0.25 (violet) to 1.5 (dark red) 
are shown.
The Milky Way reddening is not corrected.
{Alt text: A pseudo color image.}
}\label{fig:B-R-enlarge}
\end{figure}

An optical $B-R_{\rm C}$ color image of SQ is presented in figure~\ref{fig:B-R} (it should be noted that we subtracted the H$\alpha$+[N\,{\sc ii}] contribution
from the $R_{\rm C}$ band).
The color distribution around NGC~7319 and NGC~7318B, including the shock ridge, is consistent with the $B-R$ map of \citet{Mendes2004}.
The tidal extension stretching southwestward from NGC~7318A to NGC~7317 and beyond exhibits red colors, corresponding approximately to those of F-G type main-sequence stars.
As previously suggested \citep{Duc2018}, this component likely consists of an old stellar population stripped during the interaction between {NGC~7317 and NGC~7319}.

The H$\alpha$-emitting arm extending northward from the western edge of the NGC~7318A bulge shows blue colors, indicating ongoing star formation.
This blue arm continues through SQ-H and SQ-A and connects to a curved blue string located north of the shock ridge, bending toward NGC~7319.
West of the blue arm, another arm dominated by an older stellar population extends northward.
A thin blue arm or shell is visible even further west.

Within NGC~7319, the distribution of red regions in the $B-R_{\rm C}$ map closely traces the mid-infrared emission seen in JWST/MIRI images \citep{Appleton2023, Emonts2025}.
The bridge is also prominent.
The western side of the bridge in the $B-R_{\rm C}$ map curves southward and spreads into a hand-like morphology, appearing to flow into the shock ridge.
Several faint curved blue spurs, which are not prominent in H$\alpha$ emission, extend westward to southwestward north of the bridge from NGC~7319 (figure~\ref{fig:B-R-enlarge}).
This group of spurs extends across the shock ridge and connects to the northern side of the NGC~7318A disk and SQ-A.

The base of the inner tail exhibits intermediate colors ($(B-R_{\rm C})_{0} \sim$0.6-0.8,) which are typical colors in arms of Sc or Sd galaxies, whereas the eastern tip and the region around SQ-B appear blue ($(B-R_{\rm C})_{0} \sim$0.25-0.3) corresponding to starburst galaxies.
Here, the subscript 0 denotes the Milky Way reddening corrected color. 
We assumed that $\Delta$($B-R$)$=$0.11 around SQ.
SQ-B itself shows red colors, suggesting that it is a dusty star-forming region.
A group of spurs extending northward from the inner tail exhibits blue colors similar to the eastern tip of the inner tail.
These structures are likely associated with star-forming regions, consistent with the accompanying H$\alpha$ emission.
The outer tail exhibits blue colors---$(B-R_{\rm C})_{0} \sim 0.4$ (see also \citealt{Duc2018}) and the color gradually becomes bluer from the east to the west in the tail, reaching a very blue color $(B-R_{\rm C})_{0} \sim 0.25$ at the eastern side of NGC~7320.
The base of the tail, partially obscured by NGC~7320, is thus suggested to have blue or even bluer than the observable outer tail.
Together with the fact that no significant H$\alpha$ emission is detected in the outer tail (see figure~\ref{fig:BRHa}), this suggests that star formation, at least in its massive-star component, ceased only recently in the outer tail.

\section{Comparison with other wavelength data}\label{sec:comp}

\begin{figure}
 \begin{center}
  \includegraphics[width=8cm]{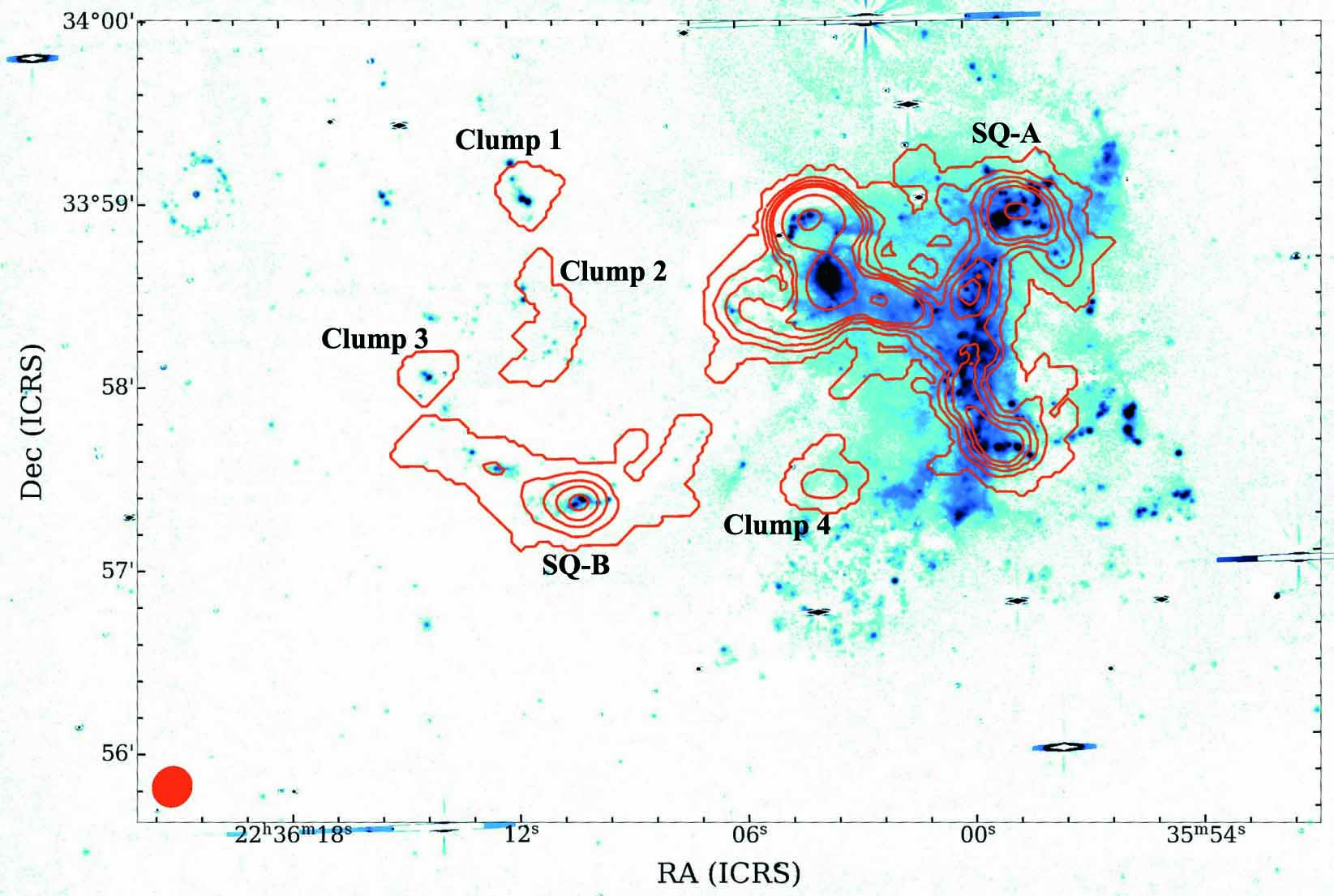} 
 \end{center}
\caption{ ALMA ACA CO (1-0) map (red contour; \citealt{Yamamoto2026}) overlaid on the Subaru H$\alpha$+[N\,{\sc ii}] image (blue color).
The overlaid image on the H$\alpha$+[N\,{\sc ii}] image is reproduced from figure~2 of \citet{Yamamoto2026}.
There seems to be a spatial correlation between CO ``Clump~4'' and a part of the SE filament (see figure~\ref{fig:Ha-large}) of the ionized gas. 
{Alt text: A contour map overlaid on a gray scale (blue color) image.}
}\label{fig:Ha-on-CO}
\end{figure}

A spatial correlation between bright CO molecular emission and H$\alpha$ emission has been noted in several previous studies (e.g., \citealt{Appleton2017, Xu2025, Emonts2025, Yamamoto2026}).
Our H$\alpha$+[N\,{\sc ii}] image also shows a clear correspondence with CO emission in the shock ridge, the bridge, SQ-A, and the arc-like structure associated with NGC~7319 and extending northward (figure~\ref{fig:Ha-on-CO}).
In addition to these features, ionized gas is detected at both the base and the tip of the arc-like structure south of NGC~7319, which is visible in JWST/MIRI images \citep{Pontoppidan2022, Appleton2023} and in ALMA ACA CO~(2-1) maps \citep{Aromal2025, Emonts2025, Yamamoto2026}.
\citet{Maeda2025} reported more extended CO~(1-0) emission from ALMA Total Power observations, covering a wider region and overlapping with the faint H$\alpha$ emission east of the ridge in our image.
According to \citet{Maeda2025}, this extended CO gas is associated with three major velocity components in SQ.
The component spatially coincident with the faint eastern H$\alpha$ emission belongs to the highest-velocity component (6243-7013 km~s$^{-1}$), thought to originate from NGC~7319 and to form part of the inner tail.
Recent high spatial resolution CO~(1-0) map obtained by \citet{Yamamoto2026} shows more conspicuous spatial coincidence between the H$\alpha$ and CO, in particular, in the inner tail and E-NE H\,{\sc ii} regions (figure~\ref{fig:Ha-on-CO}).
Clump~4 of their map is overlapped on the SE filament, though the spatial connection is marginal, suggesting a part of Clump~4 is associated with ionized gas (figure~\ref{fig:Ha-on-CO}).
In addition, faint CO emitting clumps, Clump~5 and 6 shown in figure~A1 of \citet{Yamamoto2026}, appear to be embedded within the extended ionized gas east of the ridge.
These CO clumps have a velocity of $\sim$6600~km~s$^{-1}$, which is consistent with the result of \citet{Maeda2025}. 
The spatial coincidence between the CO features and H$\alpha$ gas indicates that the extended ionized gas likely originates either from pre-existing intragroup gas that existed prior to the intrusion of NGC~7318B or from material stripped from NGC~7319.

\begin{figure}
 \begin{center}
  \includegraphics[width=8cm]{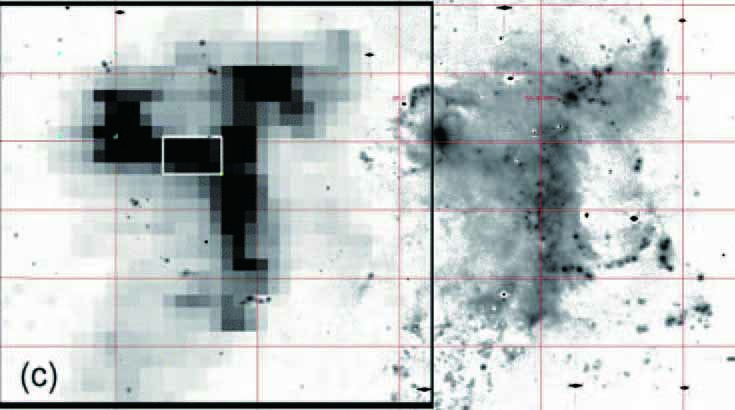} 
 \end{center}
\caption{ Comparison between the H$_2$ 0-0 S(1) image (left panel: \citealt{Cluver2010}) and the H$\alpha$+[N\,{\sc ii}] image.
A spatial correspondence between the warm molecular gas and the ionized gas is evident at the faintest emission levels in both images.
{Alt text: Two gray scale images are paralleled for comparison.}
}\label{fig:Ha-on-H2}
\end{figure}

Observations of mid-infrared rotational H$_2$ lines have shown that SQ is an exceptionally strong warm H$_2$ emitter, with major structures such as the ridge and bridge exhibiting strong spatial correlations with features at other wavelengths, including optical emission lines \citep[e.g.,][]{Appleton2006, Cluver2010, Appleton2017}.
\citet{Cluver2010} obtained deep mid-infrared images revealing extended faint H$_2$~0-0~S(1) emission beyond the bright regions.
In our study, the overall distribution of the faintest H$\alpha$+[N\,{\sc ii}] emission closely resembles that of H$_2$ emission   (figure~\ref{fig:Ha-on-H2}).

\begin{figure}
 \begin{center}
  \includegraphics[width=8cm]{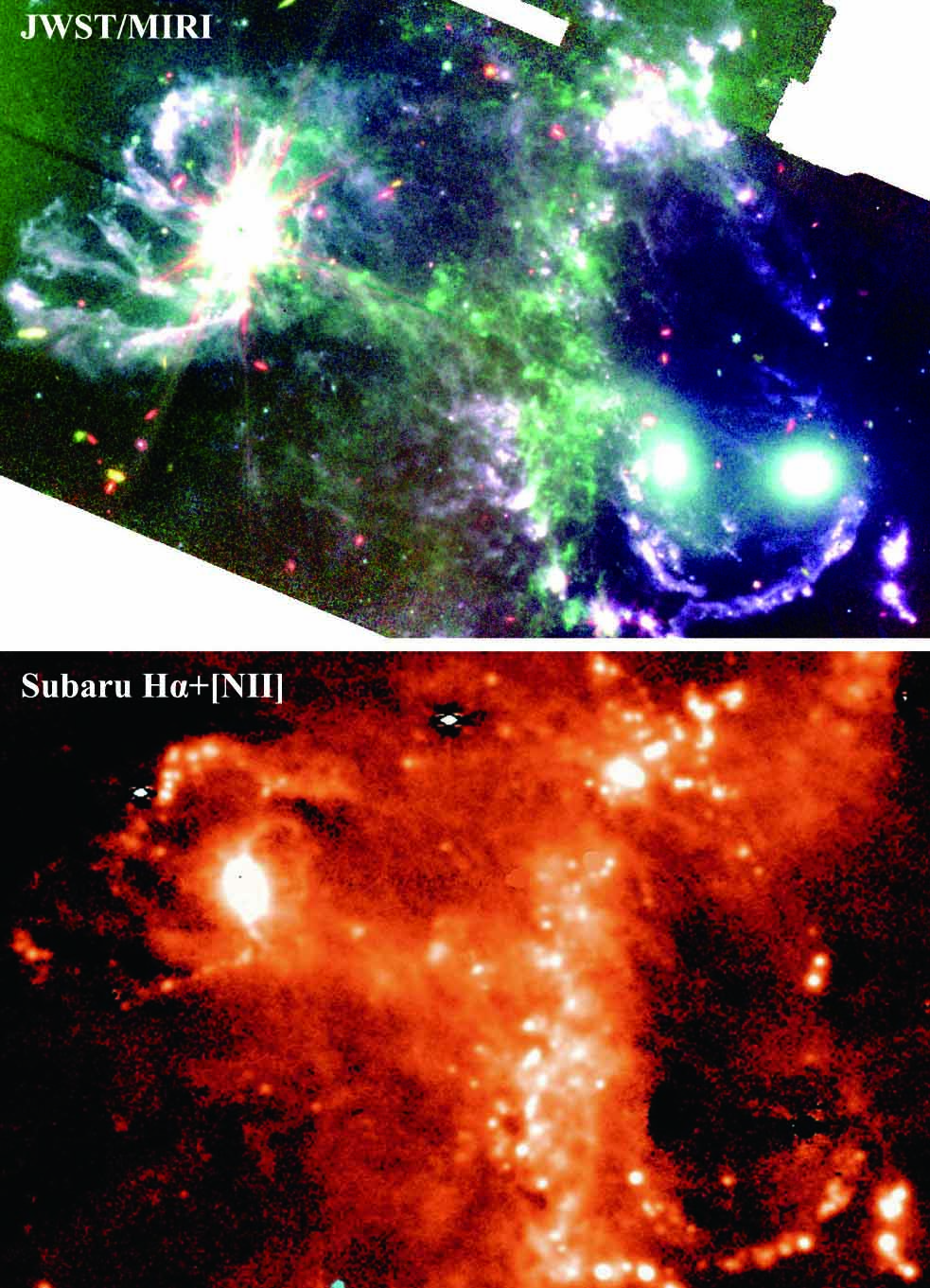} 
 \end{center}
\caption{ Top panel: The pseudo color image of SQ obtained with JWST/MIRI. F770W, F1000W, and F1500W images are assigned to blue, green, and red, respectively. 
The JWST images are taken from NASA/STScI Mikluski Archive for Space Telescopes (MAST)\footnotemark[2].
Bottom panel: The Subaru H$\alpha$+[N\,{\sc ii}] image.
{Alt text: A pseudo color image and a white - orange - black image.}
}\label{fig:JWST-Ha}
\end{figure}

JWST observations revealed the fine structure of mid infrared emission region of SQ \citep{Appleton2023}. 
The top panel of figure~\ref{fig:JWST-Ha} shows a mid-infrared image of SQ obtained with JWST/MIRI.
The image is a false-color composite in which the F770W, F1000W, and F1500W filter images taken from the JWST archive\footnote{\url{https://archive.stsci.edu/missions-and-data/jwst}} are assigned to blue, green, and red, respectively.
The F770W band mainly trace the polycyclic aromatic hydrocarbon (PAH) emission features around 7~$\mu$m with contamination of the H$_2$~00 ~ S(5) emission, while the F100-0W band includes the rotational emission line H $_2$~00 ~ S(3).
The F1500W band is dominated by thermal dust continuum emission from the intergalactic medium (IGM) and star clusters, with a possible contribution from the wing of the 17~$\mu$m PAH emission feature \citep{Appleton2023}.
The bottom panel shows the Subaru H$\alpha$+[N\,{\sc ii}] image. 
Regions appearing green or cyan in the JWST image are dominated by H$_2$ line emission, suggesting that the molecular gas is excited by shocks. 
In contrast, regions appearing purple are dominated by PAH and dust emission, likely tracing star-forming regions and their surrounding dusty environments.
Prominent H$_2$ emission is observed from the central part of the shock ridge to the bridge. 
Several H$_2$-emitting regions are identified along the bridge, spatially corresponding to bright knots in the H$\alpha$+[N\,{\sc ii}] image. 
One of these knots were investigated in detail by \citet{Appleton2023} (``shocked region in the bridge'' in figure~\ref{fig:Ha-large}).
South of the bridge, the extended region of faint H$\alpha$+[N\,{\sc ii}] emission coincides with faint green filamentary structures in the JWST image, suggesting that shock excitation contributes to the ionization of the gas in this region. 
In contrast, the region north of the bridge appears to be covered by faint purple filamentary structures. 
However, the archival MIRI images exhibit a residual background pattern, possibly due to imperfect background calibration. 
Therefore, caution is required when interpreting the surface brightness of these faint structures. 
Consequently, it is difficult to draw a firm conclusion regarding the contribution of shocks to gas ionization north of the bridge. 
Nevertheless, the extended H$\alpha$-emitting gas north of the bridge appears to be associated with PAH and dust emission.
This suggests that star formation may contribute, at least in part, to the ionization of the gas in the northern region.

In addition, several good spatial coincidences are observed between the JWST/MIRI image and the Subaru image (figure~\ref{fig:JWST-Ha}).
The H$\alpha$ filament that extends east from SQ-A spatially coincides with a green filament in the JWST image. 
The linear structure south of NGC~7319 is bright in all three JWST/MIRI bands, suggesting that both star formation and shocks contribute to the ionization of the gas in this structure.
The remarkable bright curved mid infrared filaments extended to the east of NGC~7319 also have the corresponding structure of the warm ionized gas.

\citet{Trinchieri2005} also noted a strong spatial correlation between X-ray and H$\alpha$+[N\,{\sc ii}] emission based on XMM-Newton and optical narrow-band imaging, particularly for the faint extended component east of the shock ridge.
These correlations suggest that hot X-ray gas ($T\sim 10^6$~K), warm ionized gas ($T\sim$10$^4$~K), and warm molecular hydrogen ($T \sim 10^2$K) coexist throughout the interaction region.
As mentioned in section~\ref{sec:diffuse}, the H$\alpha$, H$_2$, and X-ray luminosities of the extended gas are comparable to each other.
\citet{Guillard2022} detected extremely wide Ly$\alpha$ emission in the shock ridge of SQ and found that the escape fraction of Ly$\alpha$ photons is as large as $10-30$\%.
They discussed that the complex velocity structure and large escape fraction indicate multiple resonant scatterings of Ly$\alpha$ photons by neutral gas clouds in the shock and suggested a highly turbulent nature of the shocked region.
They also found that the luminosities of Ly$\alpha$, H$_2$, and the faintest H$\alpha$+[N\,{\sc ii}] emission  X-ray are similar within a factor of a few, proposing that dissipation of the large scale shock powers the multiphase gas in SQ.
In this study, we confirmed a morphological coincidence among the H$\alpha$, H$_2$, and X-ray emission of SQ down to the faintest levels yet observed.
Together with a similarity in the total luminosities of these emission components in SQ (section~\ref{sec:diffuse}), this morphological coincidence indicates that the energy dissipation mechanism in the shock ridge also works in the extended diffuse ionized gas.  

\begin{figure}
 \begin{center}
  \includegraphics[width=8cm]{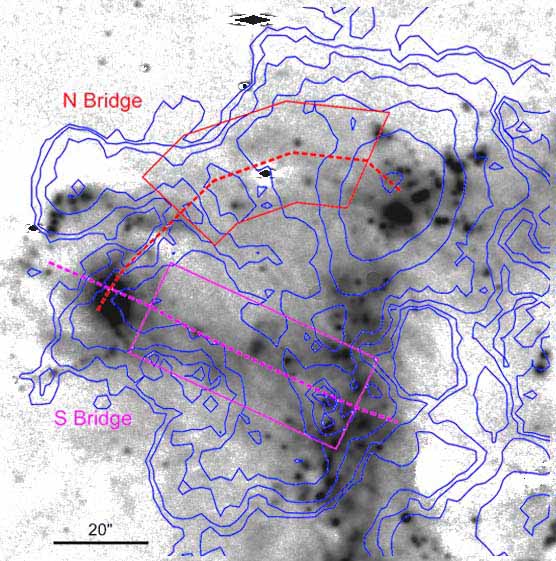} 
 \end{center}
\caption{ The H\,{\sc i} map (dark blue contours: \citealt{Rajpurohit2026}) overlapped on the H$\alpha$+[N\,{\sc ii}] image in the northern region between NGC~7319 and SQ-A.
A faint nebulosity extends along the N~Bridge of the neutral hydrogen gas.
{Alt text: A contour map overlaid on a gray scale image.}
}\label{fig:Ha-on-HI}
\end{figure}

The spatial distributions of H$\alpha$+[N\,{\sc ii}] and H\,{\sc i} emission show another correspondence.
\citet{Rajpurohit2026} obtained unprecedentedly deep H\,{\sc i} maps with MeerKAT, revealing detailed neutral hydrogen structures in SQ.
Earlier studies suggested that H\,{\sc i} and ionized gas distributions are largely anti-correlated--except in SQ-A--implying that neutral hydrogen had been ionized by collision-induced shocks (e.g., \citealt{Cluver2010}).
However, the MeerKAT data show that a substantial fraction of H\,{\sc i} and ionized gas coexist in the intragroup medium.
\citet{Rajpurohit2026} detected H\,{\sc i} associated with NGC~7319 and NGC~7320C, as well as in the bridge between NGC~7319 and the shock ridge (S~Bridge).
They also identified the N~Bridge, a curved structure connecting NGC~7319 and SQ-A.
Previous optical observations revealed a faint linear H$\alpha$ structure extending east-west north of NGC~7319 near the N~Bridge \citep{Sulentic2001, Duarte2019}.
In Chandra X-ray images, a linear feature extending from the northeast to the west-southwest overlaps with this H$\alpha$ structure.
\citet{Rajpurohit2026} argued that tidal forces associated with galaxy interactions are the most plausible origin of the two bridge structures.
Nevertheless, they also noted that the lack of a significant velocity gradient in the N~Bridge, together with its weak correspondence with features at other wavelengths, is difficult to explain.
Our deep H$\alpha$ image reveals faint diffuse ionized gas surrounding the N~Bridge, as well as several H$\alpha$ blobs distributed along it (figure~\ref{fig:Ha-on-HI}).
Furthermore, the $B-R_{\rm C}$ color map shows a curved blue tail extending from north to northeast of SQ-A along the N~Bridge, corresponding to the northeastern end of the NW tail (see figure~\ref{fig:Schematic}).
These results suggest that the N~Bridge consists of gas tidally stripped from NGC~7319, within which ongoing star formation is occurring.
The absence of a strong velocity gradient may indicate that the gas flow is oriented primarily in the plane of the sky, implying that the gas was stripped nearly sideways from the galaxy.

\begin{figure}
 \begin{center}
  \includegraphics[width=8cm]{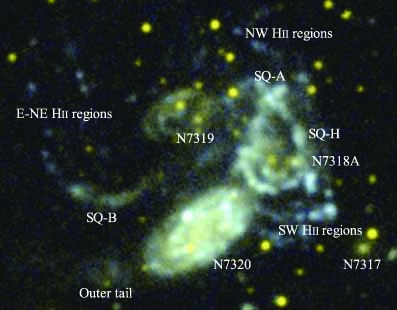} 
 \end{center}
\caption{ The GALEX UV image of SQ. 
This is a NUV/FUV composite pseudo color image and we put the labels on the image. 
The image was extracted from GALEX NGS tile taken through GALEX DR6/7 database provided by NASA/STScI MAST\footnotemark[3].  
{Alt text: A pseudo color image with labels of various features.}
}\label{fig:UV}
\end{figure}

The bright structures seen in the GALEX UV image of SQ (figure~\ref{fig:UV}: from GALEX DR6/7 database\footnote{\url{https://galex.stsci.edu/GR6/}}) correspond well to the major H$\alpha$-emitting components, namely the shock ridge, SQ-A, SQ-B, SQ-H, NGC~7319, the SW tail, the E-NE H\,{\sc ii} regions, and the SW H\,{\sc ii} regions.
These regions are likely sites of active star formation (in the case of the shock ridge, star-forming regions intermixed with shock-excited gas within the ridge).
In contrast, the bridge is not clearly visible in the UV image (figure~\ref{fig:UV}). 
This fact supports the interpretation that the bridge primarily consists of a flow of gas and dust and that its emission is dominated by shock excitation rather than star formation.
The disk of NGC~7318A, located south of SQ-H, appears bright in the UV image, whereas it is not prominent in H$\alpha$, showing only faint traces of emission. 
This suggests that star formation in the disk of NGC~7318A ceased relatively recently. 
According to \citet{Xu2005}, the age estimated from the UV emission is $t_{\rm UV}\sim 10^{8.1}$~yr, lending support to this interpretation.
A similar situation is found at the base of the outer tail. 
In section~\ref{sec:star}, we suggested, based on its optical colors and the absence of H$\alpha$ emission, that the outer tail is also in a post-starburst phase where star formation has recently terminated. \citet{Xu2005} estimated a UV age of approximately $10^{8.4}$~yr for this region, indicating that it is slightly older than the disk of NGC~7318A. 
This result is consistent with the presence of weak H$\alpha$ emission in the disk of NGC~7318A, whereas no significant H$\alpha$ emission is detected from the outer tail.

\section{Summary}\label{sec:summary}

In this study, we conducted deep narrow-band H$\alpha$+[N\,{\sc ii}] and broadband $B$ and $R_{\rm C}$ imaging of the compact galaxy group Stephan's Quintet (SQ; HCG~92) using the Suprime-Cam attached to the Subaru Telescope, achieving the deepest wide-field view to date of the warm ionized gas in the system.
The resulting images achieve unprecedented sensitivity, exposing faint diffuse components and filamentary structures that were undetected or only marginally visible in earlier optical studies. 
The H$\alpha$+[N\,{\sc ii}] map shows that well-known features---the shock ridge, the intergalactic ``bridge'', and the active star-forming regions SQ-A and SQ-B---are embedded within a much larger complex of diffuse ionized gas. 
Extended emission is detected around the shock ridge, between NGC~7319 and SQ-A, and along H\,{\sc i} structures recently identified by MeerKAT, including the N~Bridge and the S~Bridge. 
The Subaru data resolve these regions into filamentary substructures and compact knots, many of which exhibit blue optical colors indicative of ongoing star formation. 
Several of these knots coincide spatially with H\,{\sc i} concentrations, suggesting that they formed within tidally stripped neutral gas.

The optical broadband data reveal the distribution of stars and dust. 
The $B-R_{\rm C}$ color maps highlight tidal tails, spurs, and shells, and identify blue star-forming arms extending from NGC~7318A through SQ-H and SQ-A, as well as blue knots along the N~Bridge. 
Dust-rich regions in NGC~7319 match structures seen in JWST/MIRI images. The inner tail shows mixed stellar populations, whereas the outer tail is uniformly blue but lacks H$\alpha$ emission, implying that massive star formation ceased only recently.

We confirmed a strong morphological correspondence between the faintest H$\alpha$ emission and other gas phases. 
Comparisons with ALMA CO maps show that ionized gas is co-located with molecular gas in the shock ridge, the bridge, and the arc-like structures around NGC~7319. 
Similarly, warm H$_2$ emission observed by Spitzer and JWST closely matches the distribution of faint H$\alpha$, even in regions far from the main shock. 
X-ray emission also overlaps with the diffuse ionized gas, particularly east of the ridge. 
These multi-wavelength correlations demonstrate that hot ($\sim$10$^6$~K), warm ionized ($\sim$10$^4$~K), and warm molecular ($\sim$10$^2$~K) gas phases coexist over tens of kiloparsecs. 
The comparable luminosities of H$\alpha$, H$_2$, and X-rays support the interpretation that large-scale shocks---driven by the high-velocity intrusion of NGC~7318B---are the dominant energy source powering the multiphase medium.

Although this study provides the most comprehensive optical view of the warm ionized medium in SQ ever, the lack of spectroscopic information for the faint extended ionized gas prevents a more quantitative analysis.
Wide-field deep integral field spectroscopic observations will be necessary to reveal the interplay between multi-phase gas components and the origin and evolution of the intragroup gas in the compact galaxy group.

\begin{ack}
This research is based on data collected at the Subaru Telescope, which is operated by the National Astronomical Observatory of Japan. 
We are honored and grateful for the opportunity of observing the Universe from Maunakea, which has cultural, historical, and natural significance in Hawai'i.
We are grateful to the staff of the Subaru Telescope for their kind help with the observations.
We also thank the anonymous referee for the constructive comments to improve this paper.
This study was carried out in part using the facilities at the Astronomy Data Center, National Astronomical Observatory of Japan. 
This research made use of NASA's Astrophysics Data System Abstract Service, NASA/IPAC Extragalactic Database, GALEX GR6/7 database, NASA Mikulski Archive for Space Telescopes, and SDSS DR12 and DR19 databases.
\end{ack}

\section*{Funding}
This work was supported in part by Grant-in-Aid for Scientific Research No.21H04997, No.25H00672, and No.26K21726 from the Japan Society for the Promotion of Science (JSPS). 



\appendix 

\section{Candidate fossil galaxy group}

\citet{Trinchieri2005} found an X-ray source along the outer tail of SQ.
They designated it as the region D (NED ID is CXOU~J223615.0+335630), whose position is ($\timeform{22h36m14.55s}$, $\timeform{+33D56'41.0''}$), and measured its 0.3$-$3.0~keV flux of $1.1\times 10^{-14}$ erg~cm$^{-2}$~s$^{-1}$.
\citet{Barkhouse2006} observed this source with Chandra and obtained a 0.5$-$2.0~keV flux of $2.67\times 10^{-14}$ erg~s$^{-1}$~cm$^{-2}$ \citep{Barkhouse2006}.
This source is identified as an X-ray cluster \citep{Clerc2012, Yuan2025}.

\begin{figure}
 \begin{center}
  \includegraphics[width=8.5cm]{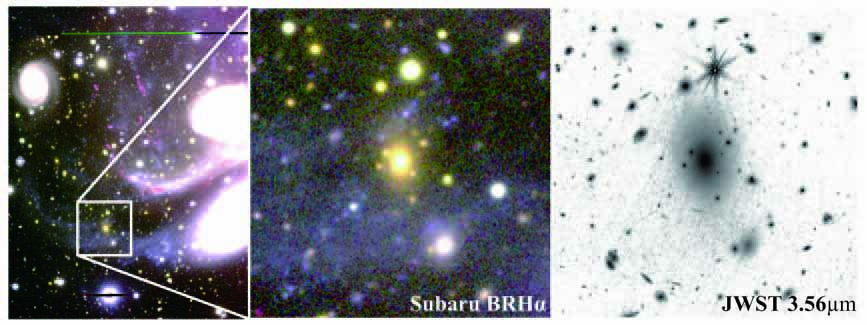} 
 \end{center}
\caption{ Fossil group candidate. Left: deep pseudo color image ($B$, $R_{\rm C}$, and N-A-L671) of SQ. Middle: enlarged image of the fossil group candidate. Right: JWST 3.56~$\mu$m image of the same region  (taken from NASA MAST\footnotemark[2]) of the middle panel.
{Alt text: Two pseudo color images (left and middle) and one gray scale image (right).}
}\label{fig:Fossil}
\end{figure}

We found an elliptical galaxy at the position of the X-ray source in our broadband images (figure~\ref{fig:Fossil}).
This galaxy is listed in SDSS~DR19 \citep{SDSS2026} as SDSS~J223614.55+335640.9, whose photometric redshift and luminosity distance are estimated as 0.149$\pm$0.035 and 705.0~Mpc in DR19, respectively.
The absolute $r$-band magnitude is -20.386, corresponding to $L_r = 1.19\times10^{10}$~$L_\odot$.
\citet{Trinchieri2005} measured the core radius of the X-ray source to be 15\farcs15, corresponding to 39.3~kpc assuming an angular distance 535~Mpc.
Assuming that this X-ray source is associated with the elliptical galaxy, we derive an X-ray luminosity $L_{\rm X}$ of $6.2\times10^{41}$ erg~s$^{-1}$ \citep{Trinchieri2005} or $1.5\times10^{42}$ erg~s$^{-1}$.
The $L_{\rm X}$ and the core radius are consistent with the $L_{\rm X}$--Core Radius relation for the sample of galaxy clusters of \citet{Barkhouse2006}.

Around the elliptical galaxy, there are spiral and dwarf galaxies that may be satellite galaxies.
In the 3.56~$\mu$m image from JWST data archive of NASA MAST\footnotemark[2], faint arc-like shaped galaxies are seen surrounding this galaxy, suggesting that it may act as a strong gravitational lens.
On the other hand, the optical luminosity and X-ray luminosity of the galaxy are rather small for a  cluster of galaxies and are instead at the level of a galaxy group.
The galaxy density around it is also low, and most of the luminosity is concentrated in the central elliptical galaxy, suggesting that this system may be a fossil group.

It should be noted that excess in our narrow-band image is observed for this galaxy (a blob seen at the bottom left corner of figure~\ref{fig:Ha-large}).
If this excess is attributed to an emission line from the galaxy, possible identifications for this emission are [O\,{\sc iii}]$\lambda 5007$ or H$\beta$.
In either case, the redshift of the galaxy of $z \sim$0.34-0.38 is suggested. 
Assuming this range of redshift is the true redshift of the galaxy, we derive a luminosity distance of more than twice that listed in DR19, indicating the absolute luminosity of the galaxy and the core radius of the X-ray emission would be $\sim$10$^{11}$ $L_\odot$ and $\sim$100~kpc, respectively.
These values are consistent with the luminosity of a central galaxy and the core radius of typical cluster of galaxies.
Even in such a case, since there is no clear evidence for galaxy clustering around the galaxy, this system would be a fossil cluster.
Spectroscopic observations are required for further discussion.

\section{Galaxies surrounding SQ}

\begin{figure*}
  \begin{center}
   \includegraphics[width=11cm]{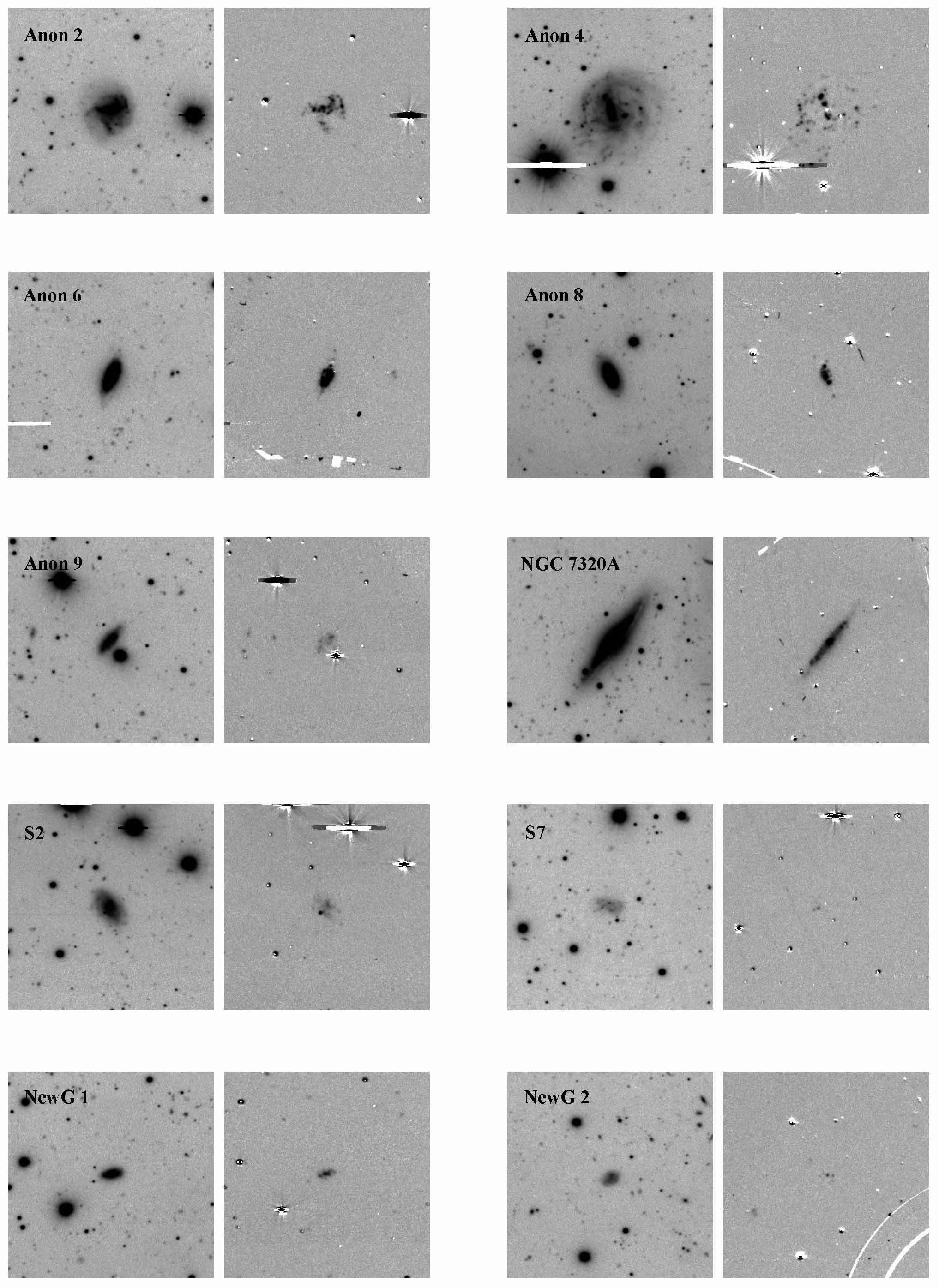} 
  \end{center}
 \caption{ Emission-line galaxies surrounding SQ. 
 $B$-band image is left and net H$\alpha$+[N\,{\sc ii}] image is right for each galaxy. North is up and east is left. The size of each image is 90\arcsec$\times$90\arcsec.
 {Alt text: Ten (10) pairs of gray scale images of galaxies.}
 }\label{fig:Anon}
\end{figure*}

The field of view of the Suprime-Cam of the Subaru Telescope camera is $34' \times 27'$, allowing us to obtain images over a wide region surrounding SQ.
A large amount of H~I gas is distributed around SQ, and several galaxies have been identified at locations where the H~I gas is concentrated \citep{Shostak1984, Williams2002, Xu2022, Cheng2023, Rajpurohit2026}.
These galaxies are also detected in our images, and all of them are disk star-forming galaxies associate with H$\alpha$+[N\,{\sc ii}] emission (figure~\ref{fig:Anon}, table~\ref{tab:gals};
The H$\alpha$ flux shown in table~\ref{tab:gals} is derived by assuming log([N\,{\sc ii}]$\lambda$6584/H$\alpha$) $= -0.6$. 
Some of the ionized gas regions of these galaxies consist of several star-forming blobs.
These galaxies are surrounding SQ, suggesting that SQ and these satellite galaxies form a group of galaxies of which SQ is located at the center.
\citet{Xu2022} and \citet{Cheng2023} argued that the extended H\,{\sc i} emission they detected is formed by past interaction between SQ and these satellite galaxies.
``NewG~1'' (see figure~\ref{fig:Anon} and table~\ref{tab:gals}) newly identified as an H$\alpha$ emitter in this work is located near a peak of the southern H\,{\sc i} ``Diffuse feature'' detected by \citet{Xu2022}, suggesting that this galaxy is also interacting with the SQ system.
NewG~1 and an elliptical galaxy KAZ~295 \citep{Cheng2023} may together have tidally stripped the H\,{\sc i} gas from the group center.
The star formation in these galaxies would be induced by this interaction.

\begin{longtable}{lcccccc}
  \caption{Properties of galaxies surrounding SQ}\label{tab:gals}  
\hline\noalign{\vskip3pt} 
  ID & RA & Dec & radial velocity & Reference & H$\alpha$ flux & H$\alpha$ luminosity \\
     &    &     & km s$^{-1}$ &  & erg s$^{-1}$ cm$^{-2}$  & erg s$^{-1}$ \\
\hline\noalign{\vskip3pt} 
\endfirsthead      
\endhead
\hline\noalign{\vskip3pt} 
\endfoot
\hline\noalign{\vskip3pt} 
\multicolumn{2}{@{}l@{}}{\hbox to0pt{\parbox{160mm}{\footnotesize
\hangindent6pt\noindent
\hbox to6pt{\footnotemark[1]\hss}\unskip%
  \cite{Williams2002} \,\,
\hbox to6pt{\footnotemark[2]\hss}\unskip%
  \cite{Xu2022} \,\,
\hbox to6pt{\footnotemark[3]\hss}\unskip%
  \cite{Cheng2023} \,\,
\hbox to6pt{\footnotemark[4]\hss}\unskip%
  \cite{Rajpurohit2026} \,\, 
\hbox to6pt{\footnotemark[5]\hss}\unskip%
  This work
}\hss}} 
\endlastfoot 
  Anon~2 & $\timeform{22h35m50.8s}$ & $\timeform{+34D09'30''}$    & 6377  & 1 & \textcolor{black}{$1.0 \pm 0.1 \times 10^{-14}$} & \textcolor{black}{$1.0 \pm 0.1 \times 10^{40}$} \\
  Anon~4 & $\timeform{22h36m40.9s}$ & $\timeform{+33D56'55''}$    & 6064  & 1 & \textcolor{black}{$9.4 \pm 1.1 \times 10^{-15}$} & \textcolor{black}{$9.5 \pm 1.1 \times 10^{39}$} \\
  Anon~6 & $\timeform{22h37m13.1s}$ & $\timeform{+34D05'08''}$    & 6072  & 1 & \textcolor{black}{$2.7 \pm 0.1 \times 10^{-14}$} & \textcolor{black}{$2.7 \pm 0.1 \times 10^{40}$} \\
  Anon~8 & $\timeform{22h35m47.5s}$ & $\timeform{+34D06'48''}$    & 5724  & 2 & \textcolor{black}{$7.9 \pm 0.5 \times 10^{-15}$} & \textcolor{black}{$7.9 \pm 0.5 \times 10^{39}$} \\
  Anon~9 & $\timeform{22h35m26.2s}$ & $\timeform{+34D08'38''}$    & 5886  & 3 & \textcolor{black}{$1.3 \pm 0.3 \times 10^{-15}$} & \textcolor{black}{$1.3 \pm 0.3 \times 10^{39}$} \\
  NGC~7320A & $\timeform{22h36m32.2s}$ & $\timeform{+33D47'44''}$ & 6729  & 2 & \textcolor{black}{$1.8 \pm 0.1 \times 10^{-14}$} & \textcolor{black}{$1.8 \pm 0.1 \times 10^{40}$} \\
  S2    & $\timeform{22h36m48.4s}$ & $\timeform{+33D41'31''}$     & 6818  & 4 & \textcolor{black}{$2.2 \pm 0.4 \times 10^{-15}$} & \textcolor{black}{$2.2 \pm 0.4 \times 10^{39}$} \\
  S7    & $\timeform{22h36m59.6s}$ & $\timeform{+33D49'53''}$     & 7278  & 4 & \textcolor{black}{$1.1 \pm 0.3 \times 10^{-16}$} & \textcolor{black}{$1.1 \pm 0.3 \times 10^{38}$} \\
  NewG~1 & $\timeform{22h35m24.9s}$ & $\timeform{+33D46'31''}$    &  ...  & 5 & \textcolor{black}{$2.3 \pm 0.3 \times 10^{-15}$} & \textcolor{black}{$2.3 \pm 0.3 \times 10^{39}$} \\
  NewG~2 & $\timeform{22h37m08.2s}$ & $\timeform{+34D05'25''}$    &  ...  & 5 & \textcolor{black}{$2.0 \pm 0.4 \times 10^{-16}$} & \textcolor{black}{$2.0 \pm 0.4 \times 10^{38}$} \\
\end{longtable}


\begin{thebibliography}{}

\bibitem[Alam et al.(2015)]{Alam2015}
Alam, S., et al.\ 2015, \apjs, 219, 12

\bibitem[Allen \& Hartsuiker(1972)]{Allen1972}
Allen, R. J. \& Hartsuiker, J. W.\ 1972, \nat, 239, 324

\bibitem[Appleton et al.(2006)]{Appleton2006}
Appleton, P. N., et al.\ 2006, \apjl, 639, L51

\bibitem[Appleton et al.(2013)]{Appleton2013}
Appleton, P. N., et al.\ 2013, \apj, 777, 66  

\bibitem[Appleton et al.(2017)]{Appleton2017}
Appleton, P. N., et al.\ 2017, \apj, 836, 76  

\bibitem[Appleton et al.(2023)]{Appleton2023}
Appleton, P. N., et al.\ 2021, \apj, 951, 104 

\bibitem[Arnaudova et al.(2024)]{Arnaudova2024}
Arnaudova, M. I., et al.\ 2024, \mnras, 535, 2269  

\bibitem[Aromal et al.(2025)]{Aromal2025}
Aromal, P., et al.\ 2025, \apj, 994, 90

\bibitem[Arp \& Kormendy(1972)]{Arp1972}
Arp, H. \& Kormendy, J.\ 1972, \apjl, 178, L101

\bibitem[Barkhouse et al.(2006)]{Barkhouse2006}
Barkhouse, W. A., et al.\ 2006, \apj, 645, 955

\bibitem[Cheng et al.(2023)]{Cheng2023}
Cheng, C., et al.\ 2023, \apj, 954, 74  

\bibitem[Clerc et al.(2012)]{Clerc2012}
Clerc, N., Sadibekova, T., Pierre, M., Pacaud, F., Le F\`{e}vre, J.-P., Adami, C., Altieri, B., \& Valtchanov, I.\ 2012, \mnras, 423, 3561 

\bibitem[Cluver et al.(2010)]{Cluver2010}
Cluver, M. E., et al.\ 2010, \apj, 710, 248 

\bibitem[Dopita \& Sutherland(1995)]{Dopita1995}
Dopita, M. A. \& Sutherland, R. S.\ 1995, \apj, 455, 468

\bibitem[Duarte Puertas et al.(2019)]{Duarte2019}
Duarte Puertas, S., Iglesias-P\'{a}ramo, J., V\'{i}lchez, J. M., Drissen, L., Kehrig, C., \& Martin, T.\ 2019, \aap, 629, A102

\bibitem[Duarte Puertas et al.(2021)]{Duarte2021}
Duarte Puertas, S., V\'{i}lchez, J. M., Iglesias-P\'{a}ramo, J., Drissen, L., Kehrig, C., Martin, T., Perez-Montero, E. \& Arroyo-Polonio, A.\ 2021, \aap, 645, A57

\bibitem[Duc et al.(2018)]{Duc2018}
Duc, P.-A., Cuillandre, J.-C. \& Renaud, F.\ 2018, \mnras, 475, L40

\bibitem[Emonts et al.(2025)]{Emonts2025}
Emonts, B. H., et al.\ 2025, \apj, 978, 111

\bibitem[Fedotov et al.(2011)]{Fedotov2011}
Fedotov, K., Gallagher, S.C., Konstantopoulos, I.S., Chandar, R., Bastian, N., Charlton, J.C., Whitmore, B. \& Trancho, G.\ 2011, \aj, 142, 42  

\bibitem[Guillard et al.(2010)]{Guillard2010}
Guillard, P., Boulanger, F., Cluver, M.E., Appleton, P.N., Pineau Des For\^{e}ts, G. \& Ogle, P.\ 2010, \aap, 518, A59

\bibitem[Guillard et al.(2012)]{Guillard2012}
Guillard, P., et al.\ 2012, \apj, 749, 158  

\bibitem[Guillard et al.(2022)]{Guillard2022}
Guillard, P., et al.\ 2022, \apj, 925, 63

\bibitem[Hickson(1982)]{Hickson1982}
Hickson, P.\ 1982, \apj, 255, 382

\bibitem[Hwang et al.(2012)]{Hwang2012}
Hwang, J.-S., Struck, C., Renaud, F. \& Appleton, P. N.\ 2012, \mnras, 419, 1780 

\bibitem[Iglesias-P\'{a}ramo et al.(2012)]{Iglesias2012}
Iglesias-P\'{a}ramo, J., L\'{o}pez-Mart\'{i}n, L, V\'{i}lchez, J. M., Petropoulou, V. \& Sulentic, J. W.\ 2012, \aap, 539, A127  

\bibitem[Konstantopoulos et al.(2014)]{Konstantopoulos2014}
Konstantopoulos, I. S., et al.\ 2014, \apj, 784, 1  

\bibitem[Lisenfeld et al.(2002)]{Lisenfeld2002}
Lisenfeld, U., Braine, J., Duc, P.-A., Leon, S., Charmandaris, V. \& Brinks, E.\ 2002, \aap, 394, 823

\bibitem[Maeda et al.(2025)]{Maeda2025}
Maeda, F., et al.\ 2025, \apj, 990, 221  

\bibitem[Mendes de Oliveira et al.(2004)]{Mendes2004}
Mendes de Oliveira, C., Cypriano, E. S., Sodr\'{e}, L, Jr. \& Balkowski, C.\ 2004, \apjl, 605, L17  

\bibitem[Miyazaki et al.(2002)]{Miyazaki2002}
Miyazaki, S., et al.\ 2002, \pasj, 54, 833

\bibitem[Moles et al.(1997)]{Moles1997}
Moles, M., Sulentic, J.W. \& M\'{a}rquez, I.\ 1997, \apjl, 485, L69

\bibitem[Natale et al.(2010)]{Natale2010}
Natale, G., et al.\ 2010, \apj, 725, 955 


\bibitem[O'Sullivan et al.(2009)]{Osullivan2009}
O'Sullivan, E., Giacintucci, S., Vrtilek, J. M., Raychaudhury, S. \& David, L. P.\ 2009, \apj, 701, 1560

\bibitem[Ohyama, et al.(1998)]{Ohyama1998}
Ohyama, Y., Nishiura, S., Murayama, T. \& Taniguchi, Y.\ 1998, \apj, 492, L25


\bibitem[Pontoppidan et al.(2022)]{Pontoppidan2022}
Pontppidan, K. M., et al.\ 2022, \apjl, 936, L14  

\bibitem[Rajpurohit et al.(2026)]{Rajpurohit2026}
Rajpurohit, K., et al.\ 2026, \apj, 1002, 18  

\bibitem[Renaud et al.(2010)]{Renaud2010}
Renaud, F., Appleton, P. N. \& Xu, C.\ 2010, \apj, 724, 80



\bibitem[SDSS Collaboration et al.(2026)]{SDSS2026}
SDSS Collaboration et al.\ 2026, \apjs, 285, 1

\bibitem[Shostak et al.(1984)]{Shostak1984}
Shostak, G. S., Sullivan, W. T. III. \& Allen, R. J.\ 1984, \aap, 139, 15

\bibitem[Stephan(1877)]{Stephan1877}
Stephan, M.\ 1877, \mnras, 37, 334

\bibitem[Sulentic et al.(2001)]{Sulentic2001}
Sulentic, J. W., Rosado, M., Dultzin-Hacyan, D., Verdes-Montenegro, L., Trinchieri, G., Xu, C., \& Pietsch, W.\ 2001, \aj, 122, 2993

\bibitem[Thompson et al.(1980)]{Thompson1980}
Thompson, A. R., Clark, B. G., Wade, C. M. \& Napier, P. J.\ 1980, \apj, 44, 151

\bibitem[Trancho et al.(2012)]{Trancho2012}
Trancho, G., Konstantopoulos, I. S., Bastian, N., Fedotov, K., Gallagher, S., Mullan, B. \& Charlton, J. C.\ 2012, \apj, 748, 102  

\bibitem[Trinchieri et al.(2003)]{Trinchieri2003}
Trinchieri, G., Sulentic, J. W., Breitscherdt, D. \& Pietsch, W.\ 2003, \aap, 401, 173

\bibitem[Trinchieri et al.(2005)]{Trinchieri2005}
Trinchieri, G., Sulentic, J. W., Pietsch, W. \& Breitscherdt, D.\ 2005, \aap, 444, 697

\bibitem[Williams et al.(2002)]{Williams2002}
Williams, B. A., Yun, M. S. \& Verdes-Montenegro, L.\ 2002, \aj, 323, 2417

\bibitem[Xu et al.(1999)]{Xu1999}
Xu, C., Sulentic, J. W. \& Tuffs, R.\ 1999, \apj, 512, 178

\bibitem[Xu et al.(2003)]{Xu2003}
Xu, C. K., Lu, N. Y., Condon, J. J., Dopita, M. \& Tuffs, R. J.\ 2003, \apj, 595, 178

\bibitem[Xu et al.(2005)]{Xu2005}
Xu, C. K., et al.\ 2005, \apj, 619, L95

\bibitem[Xu et al.(2022)]{Xu2022}
Xu, C. K., et al.\ 2022, \nat, 610, 461

\bibitem[Xu et al.(2025)]{Xu2025}
Xu, C. K., et al.\ 2025, \apj, 991, 197

\bibitem[Yagi et al.(2002)]{Yagi2002}
Yagi, M., Kashikawa, N., Sekiguchi, M., Doi, M., Yasuda, N., Shimasaku, K. \& Okamura, S.\ 2002, \aj, 123, 66

\bibitem[Yagi et al.(2007)]{Yagi2007}
Yagi, M., Komiyama, Y., Yoshida, M., Furusawa, H., Kashikawa, N., Koyama, Y. \& Okamura, S.\ 2007, \apj, 660, 1209

\bibitem[Yagi(2012)]{Yagi2012}
Yagi, M.\ 2012, \pasp, 124, 1347


\bibitem[Yagi et al.(2017)]{Yagi2017}
Yagi, M., Yoshida, M., Gavazzi, G., Komiyama, Y., Kashikawa, N. \& Okamura, S.\ 2017, \apj, 839, 65

\bibitem[Yamamoto et al.(2026)]{Yamamoto2026}
Yamamoto, M., et al.\ 2026, \apj, 1005, 114


\bibitem[Yoshida et al.(2016)]{Yoshida2016}
Yoshida, M., Yagi, M., Ohyama, Y., Komiyama, Y., Kashikawa, N., Tanaka, H. \& Okamura, S.\ 2016, \apj, 820, 48

\bibitem[Yttergren et al.(2021)]{Yttergren2021}
Yttergren, M., Misquitta, P., S\'{a}nchez-Monge, \'{A}., Valencia-S, M., Eckart, A., Zensus, A., \& Peitl-Thiesen, T.\ 2021, \aap, 656, A83

\bibitem[Yuan et al.(2025)]{Yuan2025}
Yuan, Z. S., Wen, Z. L., Xu, W., \& Han, J. L.\ 2025, \mnras, 543, 3698

\end{thebibliography}
\end{document}